\pdfoutput=1
\documentclass[manuscript]{acmart}

\usepackage[utf8]{inputenc}
\usepackage[T1]{fontenc}    
\usepackage{hyperref}       
\usepackage{url}            
\usepackage{booktabs}       
\usepackage{amsfonts}       
\usepackage{nicefrac}       
\usepackage{microtype}      
\usepackage{algorithm}
\usepackage{listings}
\usepackage{algorithmic}
\usepackage{soul} 
\usepackage{amsmath}
\usepackage{fancyhdr}       
\usepackage{graphicx}      
\usepackage{listings}
\usepackage{xcolor}
\usepackage{soul}
\usepackage{subcaption}

\AtBeginDocument{%
  }

\begin{document}

\setcopyright{cc}
\setcctype{by-nc-nd}
\acmJournal{TECS}
\acmYear{2026}
\acmMonth{7}
\acmDOI{10.1145/3829084}

\title{Energy-Efficient LLM-Based Decompilation via a Two-Stage Pipeline on Constrained Hardware}
\titlenote{This is the authors' version of the work. The definitive version is published in ACM Transactions on Embedded Computing Systems, \url{https://doi.org/10.1145/3829084}.}
\author{Rodolphe Picot}
\authornote{Corresponding author.}
\orcid{0009-0004-9715-2824}
\email{rodolphe-laurent-louis.picot@etud.polymtl.ca}

\author{Ahmad Shahnejat Bushehri}
\orcid{0000-0001-8254-7242}
\email{ahmad-2.shahnejat-bushehri@polymtl.ca}

\author{Felipe Gohring de Magalhães}
\orcid{0000-0002-0766-1421} 
\email{felipe.gohring-de-magalhaes@polymtl.ca}

\affiliation{%
  \institution{Polytechnique Montréal}
  \department{Department of Computer Engineering}
  \city{Montréal}
  \state{Québec}
  \country{Canada}
}

\author{Maroua Ben Atti}
\orcid{0000-0002-5527-2922} 
\email{maroua@humanitas.io}
\affiliation{%
  \institution{Humanitas Solutions}
  \streetaddress{Suite 101, 3875 rue Saint-Urbain}
  \city{Montréal}
  \state{Québec}
  \country{Canada}
}

\author{Alejandro Quintero}
\orcid{0000-0003-0917-8027} 
\email{alejandro.quintero@polymtl.ca}

\author{Gabriela Nicolescu}
\orcid{0000-0002-5205-9931} 
\email{gabriela.nicolescu@polymtl.ca}

\affiliation{%
  \institution{Polytechnique Montréal}
  \department{Department of Computer Engineering}
  \city{Montréal}
  \state{Québec}
  \country{Canada}
}

\renewcommand{\shortauthors}{Picot et al.}
\renewcommand{\shortauthors}{Picot et al.}

\begin{abstract}
  Recent advances in large language models (LLMs) have enabled substantial progress in decompiling binary executables. Yet, current approaches remain highly resource-intensive and mainly target single-function programs. In this work, we present a lightweight two-stage decompilation pipeline designed to operate on constrained hardware while extending LLM-based decompilation to multi-function programs. We construct a new dataset of synthetic yet structurally diverse C programs and their corresponding assembly code, generated using two distinct LLMs to enforce a deliberate distributional shift between the training and testing data. Our system relies on a fine-tuned 7B-parameter model for primary decompilation and a secondary, inference-only 24B-parameter correction model for targeted compilation-error repair, enabling efficient processing under strict memory and compute constraints. To enable a direct comparison with prior work, we adapt the \texttt{LLM4Decompile} framework for multi-function settings by automatically reconstructing unified headers while preserving cross-function dependencies. 
  
  Experimental evaluations using AST similarity, lexical similarity, compilation rate, and execution similarity show that our method achieves competitive structural and textual fidelity while surpassing \texttt{LLM4Decompile} baselines in compilation and execution success, despite operating on commodity-class hardware. Moreover, we demonstrate that our approach reduces energy consumption by 85\% compared to existing refine-based methods, making it highly suitable for sustainable deployment in resource-constrained environments.  
  
\end{abstract}

\ccsdesc[500]{Security and privacy~Software reverse engineering}
\ccsdesc[500]{Computer systems organization~Embedded systems}
\ccsdesc[300]{Computing methodologies~Natural language generation}
\ccsdesc[300]{Software and its engineering~General programming languages}
\keywords{Large Language Models, Decompilation, Embedded Systems, Energy Efficiency, Binary Analysis, Multi-function Code Generation}

\maketitle

\section{Introduction}\label{intro}
Decompiler tools aim to reconstruct high-level source code from binary executables. This capability is central to software security, including vulnerability assessment, malware analysis, and reverse engineering ~\cite{Brumley2013NativeXD, survey_binary}. This is particularly critical in resource-constrained domains like embedded systems, where analyzing firmware binaries is often the only way to audit third-party components or detect security flaws \cite{survey_vulnerability_embedding, analysis_firmwares, polar}. Traditional decompilers such as Hex-Rays IDA Pro \cite{hexrays_ida} and Ghidra \cite{ghidra2019} rely on control-flow and data-flow analyses to recover program structures, infer variable types, and rebuild control-flow graphs (CFGs). They apply large sets of expert-crafted rules and heuristics to identify program patterns (loops, branches, idioms) to lift assembly into pseudo-code \cite{enders2023dewolf}.

\begin{figure}[t]
\centering
\setlength{\tabcolsep}{0pt}
\renewcommand{\arraystretch}{0.95}

\begin{tabular}{p{0.315\textwidth} @{\hspace{4mm}}  p{0.215\textwidth} @{\hspace{4mm}}  p{0.315\textwidth}}
\toprule
\scriptsize\textbf{Original C} &
\scriptsize\textbf{Assembly (excerpt)} &
\scriptsize\textbf{Ghidra-decompiled C} \\
\midrule

\begin{minipage}[t]{\linewidth}
\vspace{0pt}
\begin{lstlisting}[language=C, basicstyle=\tiny\ttfamily, frame=none, xleftmargin=1em]
void get_student_grades(char *argv[],
                        int grades[],
                        int num_grades) {
  for (int i = 0;
     i < num_grades;
     i++) {
    grades[i] = atoi(argv[i+1]);
  }
}
\end{lstlisting}
\end{minipage}
&
\begin{minipage}[t]{\linewidth}
\vspace{0pt}
\begin{lstlisting}[language={[x86masm]Assembler}, basicstyle=\tiny\ttfamily, frame=none, xleftmargin=1em]
endbr64
push rbp
mov rbp, rsp
push rbx
sub rsp, 0x38
mov qword [str], rdi
mov qword [var_30h], rsi
mov dword [var_34h], edx
mov dword [var_14h], 0
jmp 0x12cd
mov eax, dword [var_14h]
cdqe
add rax, 1
lea rdx, [rax*8]
mov rax, qword [str]
add rax, rdx
mov rax, qword [rax]
mov edx, dword [var_14h]
movsxd rdx, edx
lea rcx, [rdx*4]
mov rdx, qword [var_30h]
lea rbx, [rcx + rdx]
mov rdi, rax
call sym.imp.atoi
mov dword [rbx], eax
add dword [var_14h], 1
mov eax, dword [var_14h]
cmp eax, dword [var_34h]
jl 0x128e
nop
nop
mov rbx, qword [var_8h]
leave
ret
\end{lstlisting}
\end{minipage}
&
\begin{minipage}[t]{\linewidth}
\vspace{0pt}
\begin{lstlisting}[language=C, basicstyle=\tiny\ttfamily, frame=none, xleftmargin=1em]
void get_student_grades(long param_1,
                        long param_2,
                        int param_3) {
  int iVar1;
  int local_1c;

  for (local_1c = 0;
     local_1c < param_3;
     local_1c = local_1c + 1) {
    iVar1 = atoi(
        *(char **)(param_1 + ((long)local_1c + 1) * 8));
    *(int *)((long)local_1c * 4 + param_2) = iVar1;
  }
  return;
}
\end{lstlisting}
\end{minipage}
\\

\bottomrule
\end{tabular}

\caption{Illustration of classical decompilation using Ghidra: original C source code (left), an excerpt of its assembly representation (middle), and the corresponding C code decompiled by Ghidra (right).}
\label{example:ghidra_decompile}
\end{figure}

In practice, however, classical decompilers like Ghidra frequently generate pseudo-code that remains low-level and difficult to interpret (see Fig. \ref{example:ghidra_decompile}): variables may be mapped to registers or opaque temporaries, control flow can be expressed with unstructured jumps (e.g., \texttt{goto}), and the output is often not directly recompilable~\cite{schwartz2010using,wang2020survey}. Compiler optimizations such as inlining, loop unrolling, and aggressive register allocation further distort the original source structure, making precise reconstruction of high-level intent extremely challenging~\cite{cifuentes1994structuring}. Even recent compiler-aware approaches like SAILR have improved performance on specific patterns but remain complex and highly specialized, requiring significant engineering effort to maintain and extend ~\cite{sailr2023}.

At the same time, embedded and resource-constrained platforms pose an additional challenge: large-scale analysis must often be performed on modest on-premises hardware rather than on multi-GPU clusters \cite{exploring_embedded_debugging, slim}. There is therefore a strong incentive to explore methods that can produce readable, recompilable code from binaries while operating under realistic hardware limitations and handling multi-function programs rather than isolated functions.

Recent work reframes decompilation as a translation task from assembly to high-level code, leveraging LLMs' syntactic and semantic modeling capabilities. Transformer-based architectures can capture long-range dependencies, structural patterns, and semantic cues directly from assembly~\cite{jiang2023nova,slade2023, remend}. In principle, well-trained LLMs can reduce reliance on hand-crafted rules and potentially produce more natural code with better readability and compilability~\cite{llm4decompile,DEGPT}.

Two broad families of LLM-based decompilation techniques have emerged. The first, which we refer to as refine-based approaches, starts from pseudo-code produced by a classical decompiler (e.g., Ghidra) and uses an LLM to refine it. DeGPT~\cite{DEGPT} improves readability and correctness; DecGPT \cite{DecLLM} incorporates compiler feedback to improve recompilability; and \texttt{LLM4Decompile}~\cite{llm4decompile} provides pre-trained models tailored to Ghidra output. These approaches leverage the strengths of classical tools while mitigating their weaknesses, though they remain dependent on the quality of the initial pseudo-code.

The second family comprises end-to-end approaches that generate C code directly from assembly, without an intermediate decompilation stage. Systems such as BTC~\cite{tan2023btc}, Slade~\cite{slade2023}, and Nova~\cite{jiang2023nova} apply hierarchical attention and other architectural refinements to improve assembly-to-C translation. \texttt{LLM4Decompile} extends this line of work by releasing a suite of models
and a benchmark focused on recompilability and executability. Subsequent refinements (e.g., context-augmented models and alignment strategies) further reduce semantic errors~\cite{REFDecompile}.

Compared to refine-based approaches, end-to-end methods eliminate reliance on decompiler-specific rules and simplify the overall pipeline. However, they must learn control-flow logic, typing, and data dependencies directly from often incomplete assembly, where jump targets and data sections may be partially or entirely absent~\cite{slade2023,jiang2023nova}. This can lead to incorrect boundary conditions, typographical errors, and subtle logical inconsistencies, which are especially problematic in safety- and mission-critical embedded contexts~\cite{wang2020survey,schwartz2010using}.

\texttt{LLM4Decompile} is the first large-scale open-source LLM family dedicated to binary decompilation, with models from 1.3B to 33B parameters fine-tuned on roughly 15 billion asm-source tokens. On HumanEval-Decompile \cite{llm4decompile} and ExeBench \cite{ExeBench}, the \texttt{LLM4Decompile-End-6.7B} model achieves successful re-execution rates of 45.4\% and 18.0\%, more than doubling the performance of Ghidra and GPT-4o; further refinement variants improve re-execution by about 16.2 points.

ReF Decompile \cite{REFDecompile} is an interactive end-to-end framework that introduces address relabeling and a binary-query mechanism, enabling the model to request missing \texttt{.rodata} information, establishing a new state of the art on HumanEval-Decompile. SK\textsuperscript{2}Decompile \cite{zhao2025sk2} adopts a two-phase strategy where one model reconstructs a structural skeleton (control flow, types), and a second model fills in semantic details, achieving around 70\% re-execution accuracy, a 21.6\% improvement over prior single-phase baselines. DecLLM \cite{DecLLM} combines classical pseudo-code with iterative GPT-3.5/4 refinement and recompilation feedback to obtain 70\% successful recompilation on standard C programs.

Collectively, these results show that LLM-based decompilers are progressing from readable pseudo-code towards functionally correct, executable code. Public benchmarks such as Decompile-Eval and HumanEval-Decompile enable systematic comparison across models and configurations. However, most of these methods are evaluated on single functions and typically assume access to substantial computational resources.

Despite the rapid progress, LLM-driven decompilation remains computationally demanding. Large models require substantial GPU memory and compute, as summarized in Table \ref{tab:sota_hardware_materials}. Fine-tuning \texttt{LLM4Decompile} models, for example, has been reported to take from 12 to 61 days on 8× A100 80GB GPUs, whereas more recent methods rely on powerful H800 GPU clusters or commercial APIs that provide access to proprietary models. Model scaling significantly influences performance, for instance, the 6B \texttt{LLM4Decompile} model doubles execution success compared to the 1B model but requires far more resources~\cite{llm4decompile}. Multi-turn agent frameworks incur additional overhead, as long interaction trajectories substantially increase token usage, latency, and deployment costs~\cite{agentsurvey}.

\par These hardware requirements are a significant barrier for many real-world scenarios where binary analysis must be performed on workstations or laptop-class GPUs, such as in embedded development labs, industrial control environments, or on-premises security analysis pipelines \cite{ravi_embedded, fuzzing_embedded, fuss, memory_mapping}. At the same time, existing benchmarks and pipelines primarily focus on single-function programs. In contrast, embedded and systems software frequently consist of interacting modules with cross-functional and cross-file dependencies. This leads to two key challenges: first, how to design resource-aware decompilation pipelines that remain effective on modest hardware, without access to multi-GPU clusters or proprietary APIs. Second, how to extend LLM-based decompilation to multi-function programs while preserving inter-function dependencies and achieving good compilation and execution success rates.

\begin{table}[h]
\centering
\footnotesize
\caption{Hardware resources reported for fine-tuning or training in recent LLM-based decompilation works.}
\label{tab:sota_hardware_materials}
\resizebox{\textwidth}{!}{
\begin{tabular}{lp{2.2cm}p{4.2cm}p{7.2cm}}
\toprule
\textbf{Work} & \textbf{Model size} & \textbf{Hardware} & \textbf{Notes} \\
\midrule

LLM4Decompile~\cite{llm4decompile} &
1.3B / 6.7B / 33B &
8$\times$ NVIDIA A100 80GB &
1.3B: 12 days on 8$\times$A100.\newline
6.7B: 61 days on 8$\times$A100.\newline
33B: partial fine-tuning (200M tokens). \\
\midrule
ReF Decompile~\cite{REFDecompile} &
6.7B (FT) &
1$\times$ NVIDIA A100-SXM4 80GB &
Training and evaluation were performed on a single A100-SXM4 80GB. \\
\midrule
SK$^{2}$Decompile~\cite{zhao2025sk2} &
Two-phase LLMs &
Cluster of NVIDIA H800 80GB GPUs &
Exact number of GPUs not disclosed. Both the skeleton and semantic phases were trained on H800 clusters. \\
\midrule
DecLLM~\cite{DecLLM} &
GPT-3.5/GPT-4 (API) &
No local training hardware &
No LLM fine-tuning performed. The system relies on GPT-3.5/4 via an API and local recompilation/testing. \\

\bottomrule
\end{tabular}
}
\end{table}

In this work, we address these challenges by proposing a two-stage, resource-aware pipeline for multi-function program decompilation, explicitly designed to run on a single consumer-grade GPU. Our main contributions are:

\begin{itemize}

    \item Lightweight two-stage decompilation pipeline. We design a pipeline in which a fine-tuned 7B-parameter model performs primary decompilation at the function level, and a larger 24B-parameter model—used only in inference mode—serves as a targeted correction agent for programs that fail to compile, thereby keeping fine-tuning costs low while improving compilation success.

    \item Adaptation of \texttt{LLM4Decompile} to multi-function settings. We adapt the \texttt{LLM4Decompile} framework to our multi-function dataset by automatically generating unified header files that preserve cross-function dependencies while maintaining compatibility with its original single-function inference design, enabling a fair comparison with existing models.
    
    \item Comprehensive evaluation under hardware constraints. We evaluate our system using AST similarity, lexical similarity, compilation rate, and execution similarity, and show that, despite operating on commodity hardware, our approach achieves competitive structural and textual fidelity and surpasses \texttt{LLM4Decompile} baselines in compilation and execution success.

    \item Temporal and energy efficiency benchmarking. We conduct a detailed analysis of runtime performance and energy consumption, demonstrating that our pipeline reduces energy usage by 85\% compared to a standard baseline (\texttt{LLM4Decompile}), thus validating its suitability for sustainable deployment in resource-constrained environments.
    
\end{itemize}

This paper is organized as follows. Section \ref{sec:methodology} details our methodology, describing the dataset generation process and our proposed two-stage workflow. Section \ref{exp&results} presents the statistical analysis of the dataset, the experimental setup—including the adaptation of LLM4Decompile—and the discussion of our results. Finally, Section \ref{sec:conclusion} provides concluding remarks.

\section{Methodology} \label{sec:methodology}
\par This section describes the construction of our multi-function dataset and the design of the two-stage decompilation pipeline. We first present the data generation process, including how source programs and test cases are synthesized and filtered, then detail the fine-tuning and inference workflows for our decompilation and correction agents.

\subsection{Data Generation}\label{DataGen}
To the best of our knowledge, there is no publicly available reference dataset that specifically targets multi-function C programs of moderate complexity and is suitable for evaluating LLM-based decompilation under resource constraints. Existing work either focuses on single-function datasets \cite{llm4decompile, DEGPT} or relies on complex projects collected from public repositories such as GitHub \cite{DecLLM, REFDecompile, tan2025decompilebench}, which often involve many files, build systems, and external dependencies, thereby complicating large-scale evaluation \cite{magnas}. To bridge this gap, we introduce a custom data generation pipeline that introduces structural complexity while maintaining a fully controlled environment.
\paragraph{Assumption} In this work, we explicitly assume that the distribution of programs encountered at inference time differs from the distribution used during training. This assumption reflects realistic deployment scenarios for decompilation systems, where binaries originate from unknown toolchains, coding styles, or compiler configurations that cannot be fully represented in a fixed training corpus. To model this setting, we deliberately induce a distributional shift by generating the training and test datasets using two distinct large language models (Google Gemini \cite{gemini2025} for training and OpenAI ChatGPT \cite{chatgpt2025} for testing).
Although both models are prompted with the same structural constraints, we expect their different generation behaviors to lead to systematic differences in program size, function granularity, and overall code complexity.
We empirically analyze and validate this assumption in Section \ref{sec:data_distrib} by comparing the statistical properties of the resulting datasets.

For each pipeline, the LLM is instructed via a structured system prompt (see Fig. \ref{prompt:dataset_generation}) to generate a named program composed of multiple functions, where each function resides in its own pair of \texttt{.c} and \texttt{.h} files. For the testing data, the generated output is accompanied by tests defined as arrays of parameter sets passed to the program. Immediately after generation, the program is compiled with \texttt{gcc} \cite{gcc} to ensure that the code is well-formed and self-contained. Only programs that compile successfully are retained. The validated programs are then stored in a MongoDB \cite{mongodb2025} collection using the following schema:

\begin{itemize}
    \item name: a string containing the program name;
    \item code: an array where each element represents a function with its name, C implementation, and associated header (\texttt{.h}) file;
    \item tests (test set only): an array of input tuples used as arguments to the main function.
\end{itemize}

In the context of decompilation, verifying that two programs behave identically for all possible inputs is undecidable. This follows from Rice's theorem \cite{rice}, which states that every non-trivial semantic property of programs, including functional equivalence, is undecidable. Consequently, rather than attempting formal equivalence proofs, we adopt an empirical strategy: for each test program, the same LLM (ChatGPT) that generated the source code is also prompted to produce a diverse set of input-output test cases. These tests act as behavioral probes that approximate functional similarity between the original and reconstructed programs despite the theoretical impossibility of exact equivalence checking.

\begin{figure}[h]
\centering
\begin{minipage}[t]{0.48\textwidth}
    \centering
    \textbf{System prompt} 
    \begin{lstlisting}[language={}, basicstyle=\tiny\ttfamily, breaklines=true, breakindent=0pt, frame=lines, framesep=2mm]
You are an experienced C code generator. You will generate one complete, testable C program composed of 10 to 20 functions. Each function must be placed in its own file: one `.c` file for the function implementation and one `.h` file for the declaration. All code must follow good C practices: avoid global variables, keep functions short and well-named, and use clear headers. Include `#include` statements when needed (e.g., math.h for `sqrt`, stddef.h for `NULL`). Return a valid JSON object with exactly three keys:
    - `name`: string, the name of the program.
    - `code`: list of objects. Each object contains the keys `name` (function name), `.h` (header code, except for main), `.c` (C code).
    - `tests`: list of test input tuples to use for testing the main function (at least 15 diverse cases, including edge cases). # only for testing data
Functions' names have to be the same used in includes and signatures. Each `.h` must contain only one function signature. Each `.c` must contain only one function definition. Don't reuse program names from the provided list. Don't include file manipulation. Ensure the code compiles. Avoid double escaped characters (e.g., don't use '\\n').
    \end{lstlisting}
\end{minipage}
\hfill
\begin{minipage}[t]{0.48\textwidth}
    \centering
    \textbf{User prompt} 
    \begin{lstlisting}[language={}, basicstyle=\tiny\ttfamily, breaklines=true, breakindent=0pt, frame=lines, framesep=2mm]
Generate a new C program following the instructions above. Already used program names: 

<NAME_ALREADY_PRESENT>

Ensure the generated code is syntactically correct and includes a `main` function.
    \end{lstlisting}
\end{minipage}
\caption{System and user prompts used in our pipeline for dataset generation.}
\label{prompt:dataset_generation}
\end{figure}

\par The prompts used for program generation enforce good C coding practices: each function must be short, well-named, and placed in its own pair of \texttt{.c} and \texttt{.h} files; global variables and file manipulation are forbidden; and necessary standard headers (\texttt{<math.h>}, \texttt{<stddef.h>}, etc.) must be included when required
. To encourage diversity, each request provides the LLM with the list of program names already present in the database and instructs it not to reuse them, thereby reducing the risk of near-duplicate samples.

\par For the test set, we apply additional filtering to ensure the quality and usefulness of the automatically generated test cases. We discard programs when test outputs are identical across most test cases (suggesting weak or trivial tests). We also filter out programs whose test inputs are highly redundant or cover only narrow portions of the input space, as well as programs that perform file I/O, which would complicate automated execution, even though such behavior is explicitly disallowed in the prompt
.

\subsection{Workflow}
\begin{figure}[h]
    \centering
    \includegraphics[width=\textwidth]{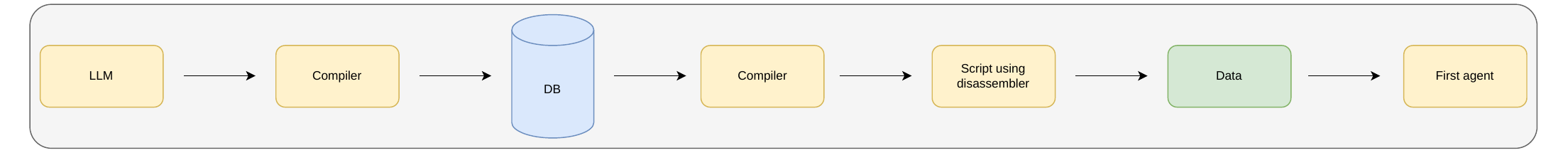}
    \caption{First model's fine-tuning workflow}
    \label{fig:fine_tuning}
\end{figure}

\begin{figure}[h]
    \centering
    \includegraphics[width=0.75\textwidth]{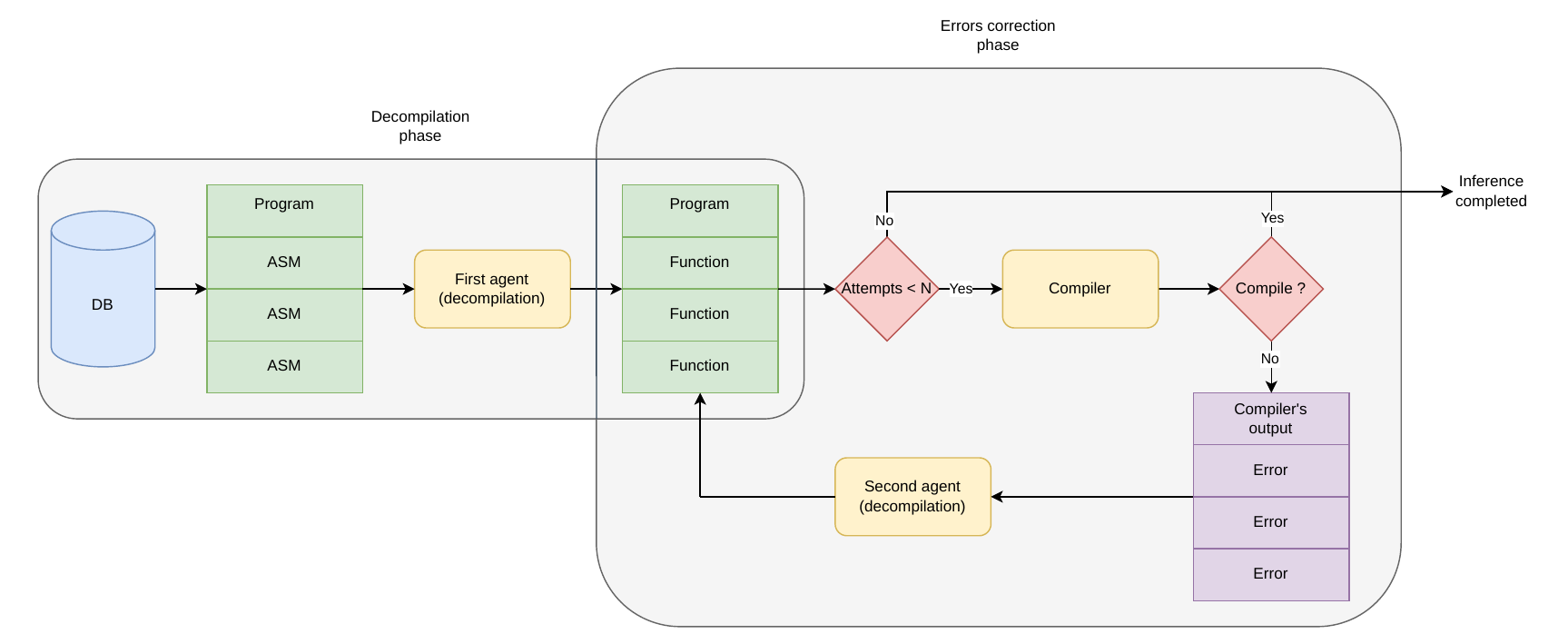}
    \caption{Two-stage inference workflow for the decompilation (left) and error correction (right) phases}
    \label{fig:workflows}
\end{figure}

Our decompilation pipeline consists of two main components:
\begin{enumerate}
    \item a fine-tuned 7B-parameter model that performs function-level decompilation from assembly to C, and
    \item a 24B-parameter correction agent, used only at inference time, that repairs compilation errors by editing the generated C code.
\end{enumerate}
Fig. ~\ref{fig:fine_tuning} summarizes the data pipeline used to fine-tune the first decompilation agent, and Fig.~\ref{fig:workflows} shows the two-stage inference workflow.

\subsubsection{Fine-tuning the first model}
Starting from the MongoDB collection of multi-function C programs, a Python script iterates over each program, by first writing all functions into temporary \texttt{.c} and \texttt{.h} files and compiling the program using \texttt{gcc} \cite{gcc}. For each successfully compiled binary, \texttt{radare2} \cite{radare2_tool} is then invoked through the \texttt{r2pipe} library to disassemble all functions and extract their corresponding assembly representations. For every function, a supervised training example is constructed by pairing the function’s assembly code as input with its original C implementation as the target, along with the list of other user-defined functions in the same program and the set of imported library calls used. Each training instance is subsequently serialized in a chat-based format consisting of a system prompt and a user prompt (see Fig. ~\ref{fig:ft_prompts}). The system instruction defines the model’s role as a C code translator and enforces strict generation constraints, including adherence to modern C (C99+) conventions, avoidance of unnecessary dynamic memory allocation as in \cite{tinybox}, clear and readable variable naming, and the inclusion of appropriate standard headers. The user prompt provides the assembly of the target function (<ASSEMBLY\_FUNCTION>), along with lists of other user-defined (<OTHER\_FUNCTIONS>) and imported (<IMPORTED\_FUNCTIONS>) functions available in the program. The model is instructed to output only a \texttt{JSON} object containing the translated C function as a string, which simplifies downstream parsing.

These structured prompt–response pairs are stored in \texttt{JSONL} format and consumed by the fine-tuning framework to train the first agent. We use the \texttt{Mistral-7B-Instruct-v0.3} model \cite{mistral} as the base, adapting it with parameter-efficient techniques as detailed in Section \ref{set-up}.

\subsubsection{Inference and error-correction phases}

\begin{figure}[h]
\centering
\begin{minipage}[t]{0.48\textwidth}
    \centering
    \textbf{System prompt}
    \begin{lstlisting}[language={}, basicstyle=\tiny\ttfamily, breaklines=true, breakindent=0pt, frame=lines, framesep=2mm]
You are a C code translator specialized in converting assembly functions into clean, readable, and valid C code. Your role is to generate a single valid C function, using only the specified allowed and imported functions.

Follow modern C (C99+) conventions:
    - Use char *argv[] instead of char **argv
    - Use variable-length arrays (char buffer[length];) when possible
    - Do not use malloc, alloca, or fixed-size buffers unless explicitly required
    - Avoid pointer-based allocation unless copying from a provided pointer
    - Make the code easy to read for beginner or intermediate C developers
    - Always include the standard C includes required for imported functions

Output only a JSON with one key: "response", whose value is the C function as a string.
    \end{lstlisting}
\end{minipage}
\hfill
\begin{minipage}[t]{0.48\textwidth}
    \centering
    \textbf{User prompt}
    \begin{lstlisting}[language={}, basicstyle=\tiny\ttfamily, breaklines=true, breakindent=0pt, frame=lines, framesep=2mm]
Translate the following assembly function into valid C code:

<ASSEMBLY_FUNCTION>

You are only allowed to use these user-defined functions:

<OTHER_FUNCTIONS>

You may use these standard/imported functions, which are available
globally in the program:

<IMPORTED_FUNCTIONS>

Follow the rules strictly: valid C, no explanation, no extra prefix,
only the function inside the JSON "response" key.
    \end{lstlisting}
\end{minipage}
\caption{System and user prompts used to build fine-tuning examples for the first agent.}
\label{fig:ft_prompts}
\end{figure}

Fig. ~\ref{fig:workflows} depicts the two-stage inference workflow. In the decompilation phase (left), the fine-tuned 7B model (\texttt{Mistral-7B-Instruct-v0.3} \cite{mistral}) receives, for each function, the disassembled assembly code and produces the corresponding C implementation. The outputs for all functions of a given program are written to disk and compiled together.
If the compilation succeeds, the program is accepted as a valid decompilation. Otherwise, we enter the error-correction phase (right). In this phase, only the files associated with compilation errors are processed by a second, larger LLM: \texttt{Mistral-Small-3.2-24B-Instruct-2506-Q4\_K\_M} \cite{mistraltriangle} (a pre-quantized GGUF variant). This agent is used exclusively in inference mode and is not fine-tuned, which significantly reduces overall training cost while still providing strong correction capabilities.

\begin{figure}[h]
\centering

\begin{minipage}[t]{0.48\textwidth}
    \centering
    \textbf{System prompt}
    \begin{lstlisting}[language={}, basicstyle=\tiny\ttfamily, breaklines=true, breakindent=0pt, frame=lines, framesep=2mm]
"You are an assistant that fixes erroneous C functions.\n"
"You are given:\n"
    "- A dictionary with one or more C functions, where each key is the name of the function, and the value is its C code.\n"
    "- A compiler error/warning associated with those functions.\n\n"
    "- A dict with function you have to use for each functions reviewed when the error/warning allows you to do\n"
"Your task:\n"
    "- Fix only the function that requires changes based on the provided error/warning.\n"
    "- keep includes for function.s you answer"
    "- Read well code before modifying it to know what you modify, for example you can't modify 'argv'\n"
    "- Try to identify the logic behind the code to preserve it\n"
    "- Avoid cast if it's possible, for example casting 'argv' is NEVER a good idea\n"
    "- You have to avoid modifying which functions are called or the number of parameters UNLESS YOU HAVE NO CHOICE but you can modify the type of parameters and of return \n"
    "- If you modify which function is called, this function will be added to the list of functions you have to use provided at the next round\n"
    "- You don't have header file of C file/function, a header file has only the definition of the function and will be automatically modified\n"
    "-if you modify the types of parameters/return value in C code\n"
"Output format:\n"
    "- Wrap your entire JSON result in a Markdown code block using triple backticks with 'json'.\n"
    "- The JSON must be a dictionary where:\n"
    "- Each key is the name of a corrected function. (don't modify functions' names)\n"
    "- Each value is the corrected C code as a valid JSON string, escaped as follows:\n"
    "- Use `\n` for newlines (not actual newlines)\n"
    "- Escape double quotes `"` as `\"`\n"
    "- Escape backslashes `\` as `\\`\n"
    "- **DO NOT escape single quotes `'` - leave them exactly as-is**\n"
    "- The final string must be valid when parsed using `json.loads()` in Python.\n"
"Strict Rules:\n"
    "- The entire output must be valid JSON and nothing else outside the code block.\n"
    "- Do NOT explain or add text outside the JSON.\n"
    "- Do NOT wrap the JSON inside another object like 'response'.\n"
    "- Do NOT omit the backticks. Output must start with ```json and end with ```.\n"
    \end{lstlisting}
\end{minipage}
\hfill
\begin{minipage}[t]{0.48\textwidth}
    \centering
    \textbf{User prompt}
    \begin{lstlisting}[language={}, basicstyle=\tiny\ttfamily, breaklines=true, breakindent=0pt, frame=lines, framesep=2mm]
"Here are the C functions:\n\n"

<CODES>

f"Here are the compiler errors/warnings:\n\n"

<function_error>

f"Here the dict with functions you have to try to use:\n\n" 

<FUNCTIONS_TO_USE>

"Please return only the corrected C functions in the JSON format described above."
    \end{lstlisting}
\end{minipage}
\caption{System and user prompts used in our pipeline for the correction agent.}
\label{prompt:fix_agent}
\end{figure}

For each failing compilation attempt, we analyze the compiler diagnostics to determine whether the error is confined to a single source file, involves interactions across multiple files (such as mismatched function signatures), or corresponds to multiple distinct errors within the same file. Based on this classification, we construct an input for the correction agent that includes the relevant C functions, represented as a dictionary mapping function names to their code, along with the associated compiler error and warning messages, and a dictionary of functions that the agent is encouraged to use when modifying call sites (see Fig. \ref{prompt:fix_agent}). The system prompt then instructs the agent to modify only the functions necessary to resolve the reported errors, to avoid unnecessary changes to function calls or argument counts unless strictly required by the diagnostics, to preserve the underlying logic of the code, and to return the corrected functions as a JSON object enclosed within a Markdown code block. However, this simplification comes at a cost: the correction agent operates with limited context and therefore achieves lower overall performance than a fully fine-tuned system that would reprocess the entire program at once.

\begin{figure}[t]
\centering
\setlength{\tabcolsep}{4pt}
\renewcommand{\arraystretch}{0.95}

\begin{tabular}{p{0.48\textwidth} p{0.48\textwidth}}
\toprule
\scriptsize\textbf{Incorrect decompiled version} &
\scriptsize\textbf{Corrected decompiled version after repair} \\
\midrule

\begin{minipage}[t]{\linewidth}
\vspace{0pt}
\begin{lstlisting}[language=C, basicstyle=\scriptsize\ttfamily, frame=none, xleftmargin=1em]
#include "currency_conversion.h"
#include <stddef.h>
#include <stdlib.h>

float currency_conversion(const char* amount_str,
                          const char* rate_str) {
    return strtof(amount_str) * strtof(rate_str);
}
\end{lstlisting}
\end{minipage}
&
\begin{minipage}[t]{\linewidth}
\vspace{0pt}
\begin{lstlisting}[language=C, basicstyle=\scriptsize\ttfamily, frame=none, xleftmargin=1em]
#include "currency_conversion.h"
#include <stddef.h>
#include <stdlib.h>

float currency_conversion(const char* amount_str,
                          const char* rate_str) {
    return strtof(amount_str, NULL) * strtof(rate_str, NULL);
}
\end{lstlisting}
\end{minipage}\\

\bottomrule
\end{tabular}

\caption{Example of a single-file compilation error.}
\label{example:one_file}
\end{figure}

The correction process operates under three typical scenarios:
\paragraph{Single-file errors} When the compiler reports an error that can be attributed to a single file, only that file is forwarded to the correction agent. Fig.~\ref{example:one_file} shows such a case, where an incorrect use of the standard function \texttt{strtof} leads to a compilation error. The agent receives the faulty implementation of \texttt{currency\_conversion} and the compiler diagnostic, and returns a patched version that correctly calls \texttt{strtof} without spurious arguments.

\paragraph{Multiple errors in a single file} In some cases, several independent errors occur within the same file. Fig.~\ref{example:one_file_two_errors} illustrates an example where the calls to \texttt{calculateBMR} and \texttt{calculateWaterIntake} use incorrect argument lists. Here, the correction proceeds iteratively: after the agent returns a first corrected version that resolves the initial error, the updated file is recompiled. If new errors appear, the latest version—not the original one—is sent back to the correction agent. This loop continues until the program compiles successfully or a maximum number of attempts is reached.

\begin{figure}[t]
\centering
\setlength{\tabcolsep}{4pt}
\renewcommand{\arraystretch}{0.95}

\begin{tabular}{p{0.48\textwidth} p{0.48\textwidth}}
\toprule
\scriptsize\textbf{Incorrect decompiled version} &
\scriptsize\textbf{Corrected decompiled version after repair} \\
\midrule

\begin{minipage}[t]{\linewidth}
\vspace{0pt}
\begin{lstlisting}[language=C, basicstyle=\scriptsize\ttfamily, frame=none, xleftmargin=1em]
// ... includes

int main(int argc, char *argv[]) {

    // ... code

    double bmr = calculateBMR(weight, height, age);

    // ... code

    double waterIntake = calculateWaterIntake(weight, height);

    // ... code

    return 0;
}
\end{lstlisting}
\end{minipage}
&
\begin{minipage}[t]{\linewidth}
\vspace{0pt}
\begin{lstlisting}[language=C, basicstyle=\scriptsize\ttfamily, frame=none, xleftmargin=1em]
// ... includes

int main(int argc, char *argv[]) {

    // ... code

    double bmr = calculateBMR(weight, height, age, isMale);

    // ... code

    double waterIntake = calculateWaterIntake(weight);

    // ... code

    return 0;
}
\end{lstlisting}
\end{minipage}
\\

\bottomrule
\end{tabular}

\caption{Example of multiple compilation errors within a single file.}
\label{example:one_file_two_errors}
\end{figure}

\paragraph{Multi-file errors}  When diagnostics suggest that the error arises from interactions between multiple files—for example, incompatible pointer types between \texttt{main} and \texttt{readIntegerArray}—all implicated files are sent together to the correction agent (Fig.~\ref{example:two_files}). This allows the model to reason about cross-file dependencies, such as function prototypes and call sites, and to apply consistent updates across the relevant compilation units.

\begin{figure}[t]
\centering
\setlength{\tabcolsep}{3pt}
\renewcommand{\arraystretch}{0.95}

\begin{tabular}{p{0.32\textwidth} p{0.32\textwidth} p{0.32\textwidth}}
\toprule
\scriptsize\textbf{Incorrect caller} &
\scriptsize\textbf{Callee definition} &
\scriptsize\textbf{Corrected caller after repair} \\
\midrule

\begin{minipage}[t]{\linewidth}
\vspace{0pt}
\begin{lstlisting}[language=C, basicstyle=\tiny\ttfamily, frame=none, xleftmargin=1em]
// ... includes

int main(int argc, char *argv[]) {

    // ... code

    readIntegerArray(array, argv + 2, argc - 2);

    // ... code

    return 0;
}
\end{lstlisting}
\end{minipage}
&
\begin{minipage}[t]{\linewidth}
\vspace{0pt}
\begin{lstlisting}[language=C, basicstyle=\tiny\ttfamily, frame=none, xleftmargin=1em]
#include "readIntegerArray.h"
#include <stdio.h>
#include <stdlib.h>

void readIntegerArray(int* arr,
                      const char** str,
                      int size) {
    for (int i = 0; i < size; ++i) {
        arr[i] = atoi(str[i]);
    }
}
\end{lstlisting}
\end{minipage}
&
\begin{minipage}[t]{\linewidth}
\vspace{0pt}
\begin{lstlisting}[language=C, basicstyle=\tiny\ttfamily, frame=none, xleftmargin=1em]
// ... includes

int main(int argc, char *argv[]) {

    // ... code

    readIntegerArray(array, (const char**)argv + 2, argc - 2);

    // ... code

    return 0;
}
\end{lstlisting}
\end{minipage}
\\

\bottomrule
\end{tabular}

\caption{Example of a two-file compilation error. The incorrect caller (left) is shown alongside the callee definition (middle); the corrected caller after repair is shown on the right.}
\label{example:two_files}
\end{figure}

Throughout this process, only erroneous files and a limited amount of context are passed to the second-stage agent. This design is crucial for operating under resource constraints: even though the correction model has 24B parameters, we load only 21 of its 40 layers onto the GPU and restrict the context window to 4,500 tokens, thereby keeping memory usage manageable. At the same time, focusing the correction stage on a small subset of files reduces token consumption and latency compared to re-decompiling entire programs.

In summary, the proposed two-stage workflow combines a fine-tuned, resource-efficient decompilation agent that operates at the function level with a larger, inference-only correction agent that is invoked selectively to address compilation errors. This architecture enables high compilation and execution success rates while remaining compatible with strict hardware and energy constraints, as quantified in Section \ref{exp&results}.

\section{Experiments and results}\label{exp&results}
This section evaluates the proposed two-stage decompilation pipeline and compares it against adapted \texttt{LLM4Decompile} baselines. We first present the statistical characteristics and distribution of the generated datasets. We describe the experimental setup, report quantitative results using structural, lexical, compilation, and execution metrics, and analyze resource usage and energy consumption under constrained hardware.

\subsection{Data distribution}\label{sec:data_distrib}
Before evaluating decompilation performance, we analyze the statistical properties of the generated datasets. This analysis directly tests the assumption introduced in Section \ref{DataGen}, namely that using two different LLMs for data generation induces a meaningful distributional shift between the training (Gemini) and testing (ChatGPT) sets. Specifically, we expect differences in program granularity, function count, and overall code complexity, even though both datasets are generated under identical structural constraints.

\begin{figure}[h]
    \centering
    \includegraphics[width=0.38\textwidth]{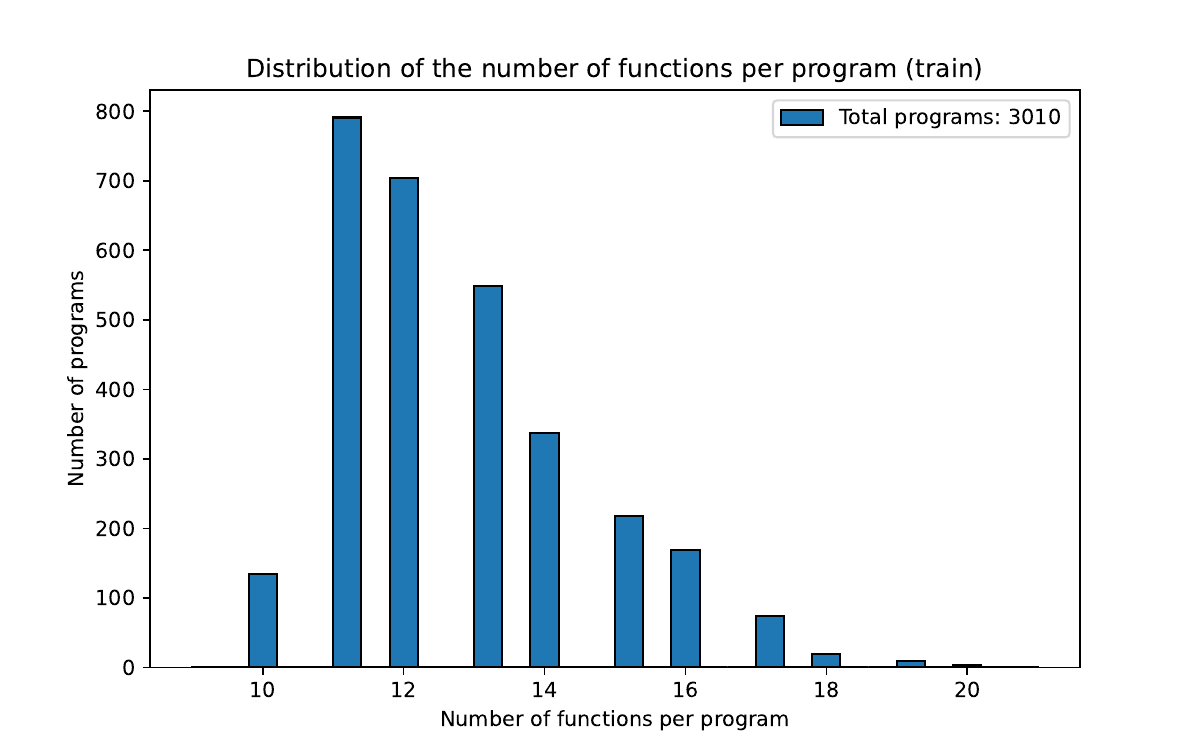}
    \includegraphics[width=0.38\textwidth]{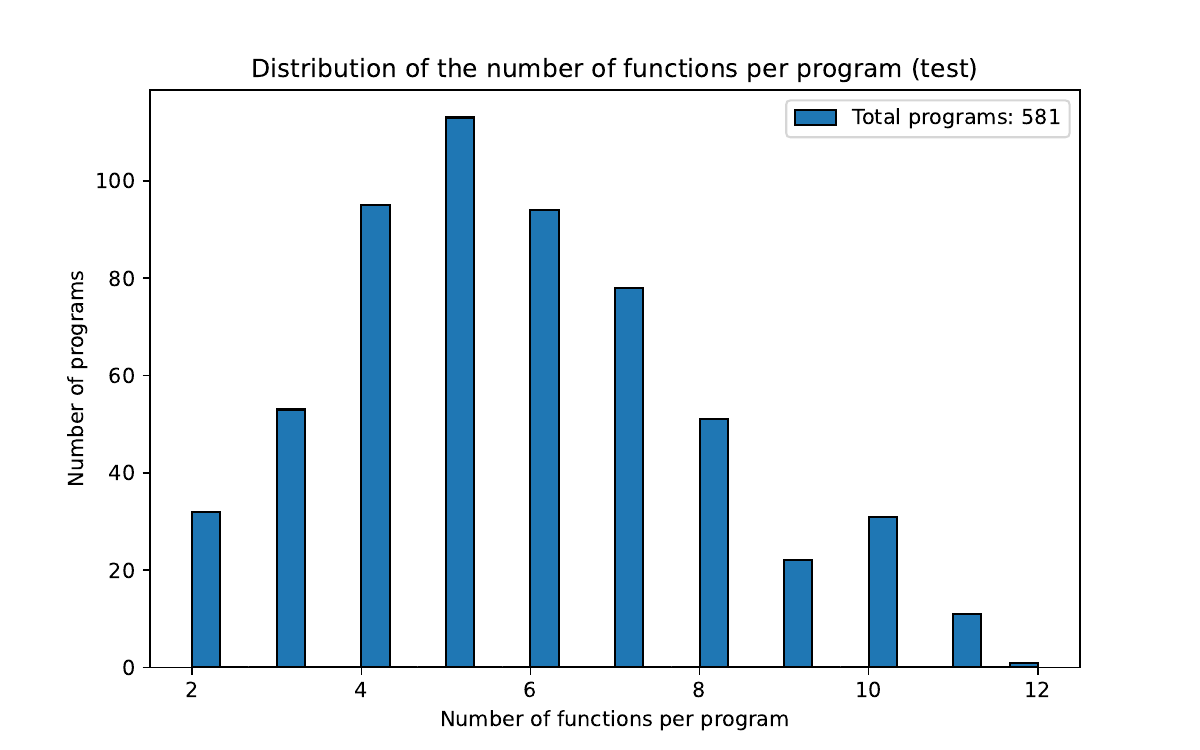}
    \caption{Number of functions per program for the training set (left) and the test set (right).}
    \label{fig:nb_functions_per_program}
\end{figure}

\begin{figure}[h]
    \centering
    \includegraphics[width=0.38\textwidth]{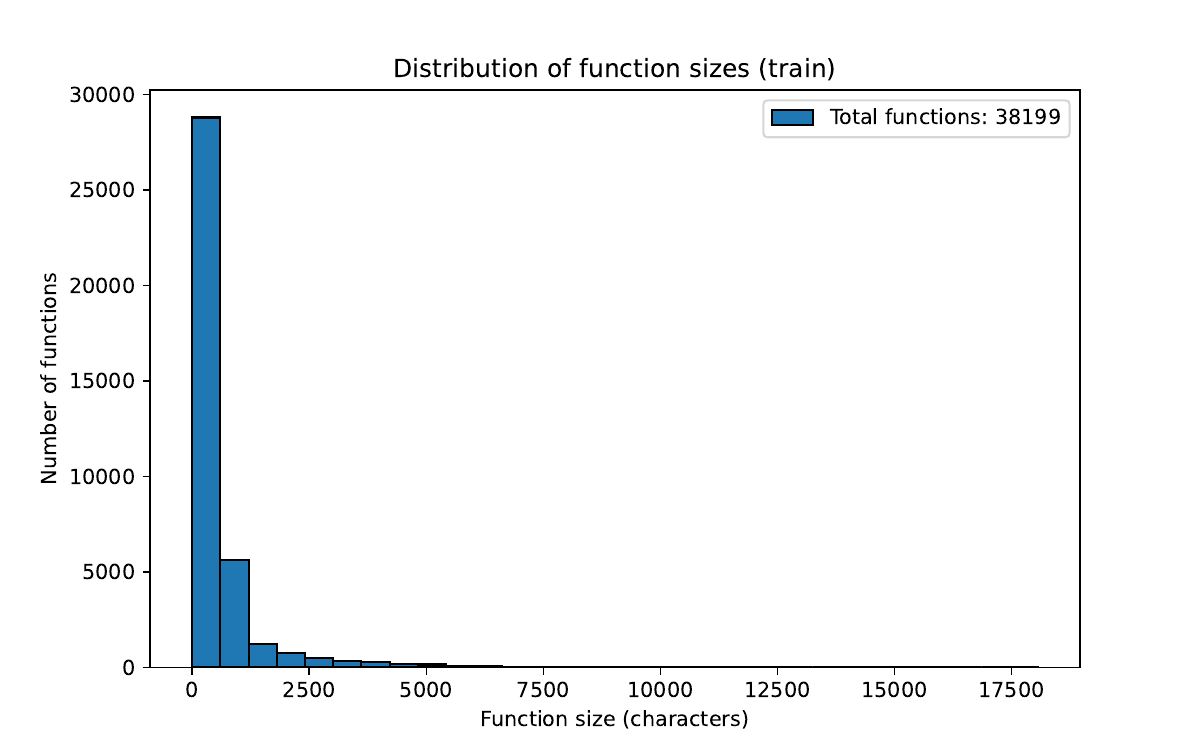}
    \includegraphics[width=0.38\textwidth]{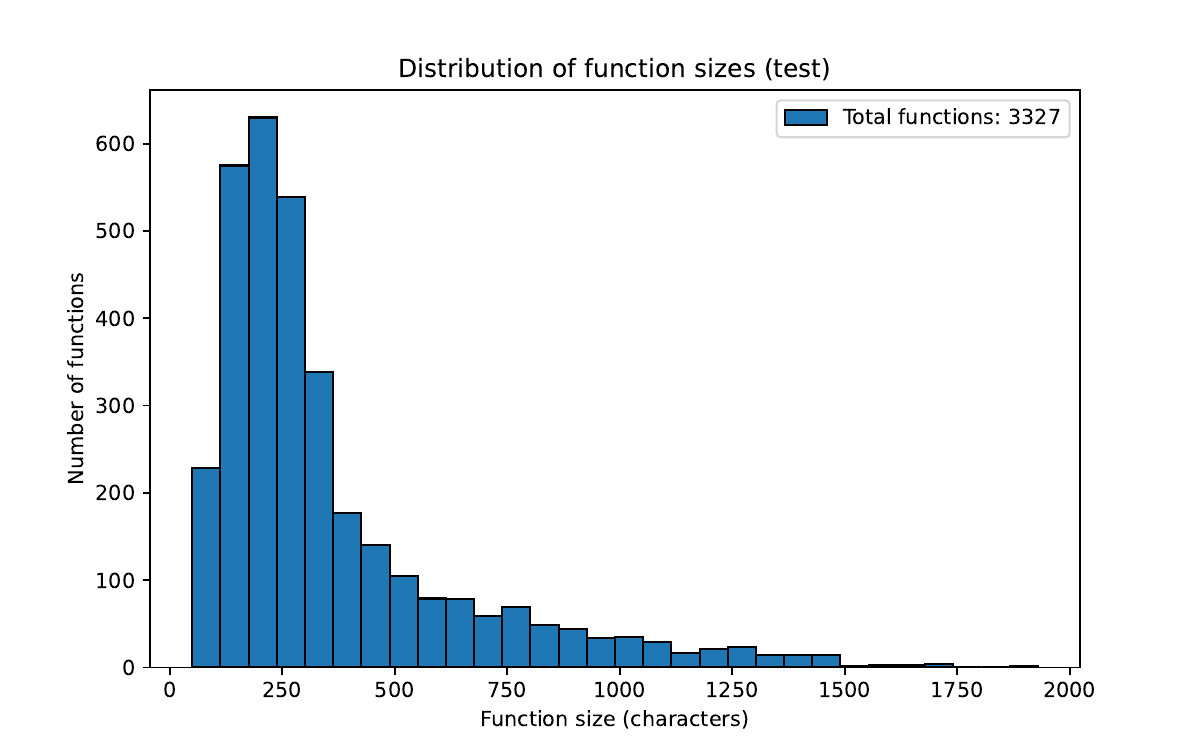}
    \caption{Size of functions for the training set (left) and the test set (right)}
    \label{fig:size_functions}
\end{figure}

\begin{figure}[h]
    \centering
    \includegraphics[width=0.38\textwidth]{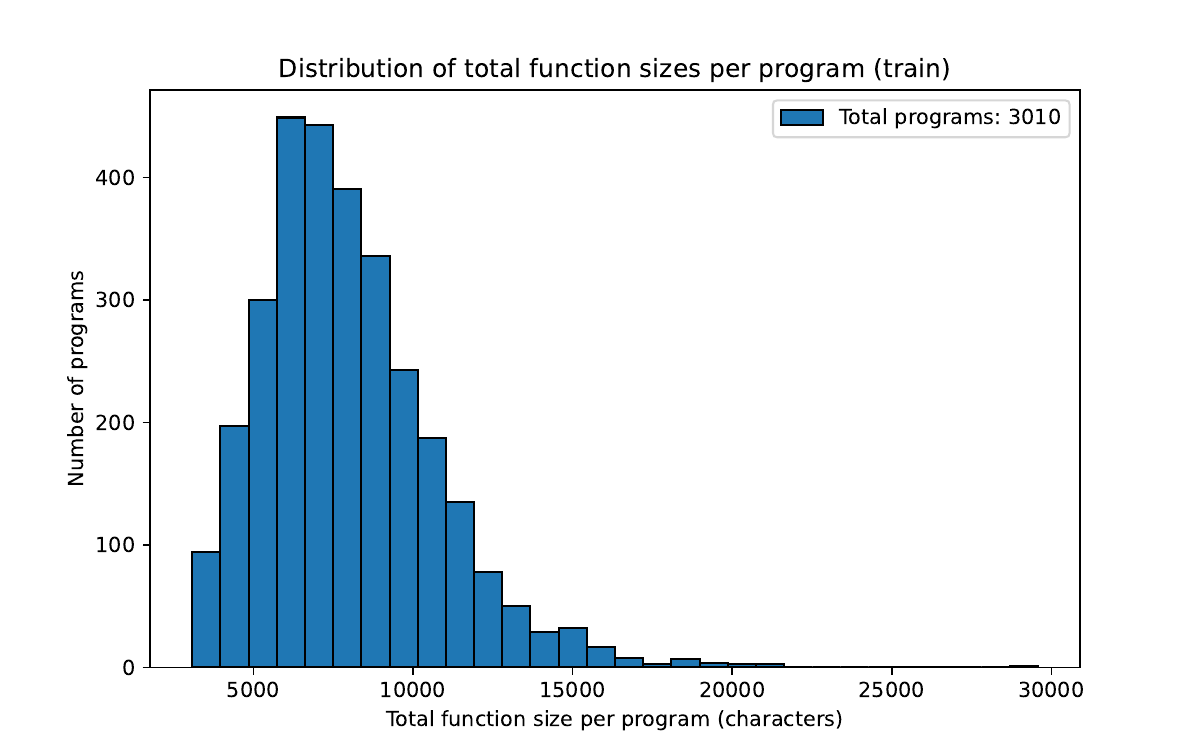}
    \includegraphics[width=0.38\textwidth]{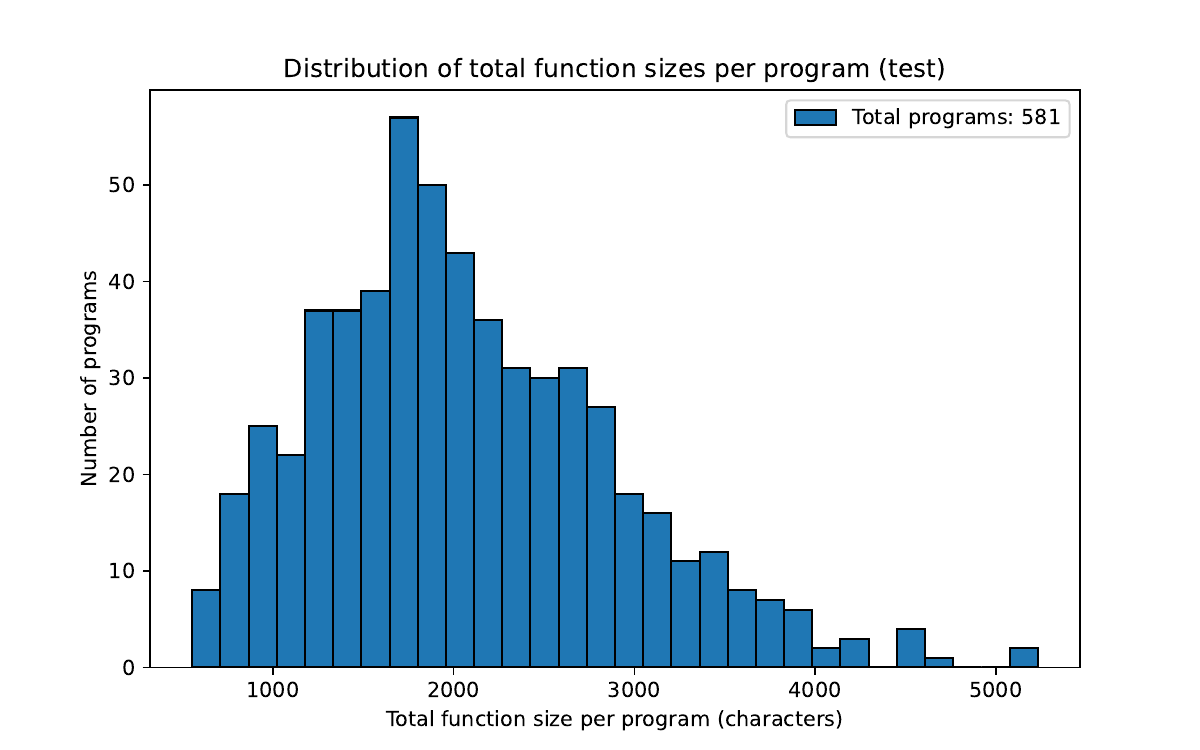}
    \caption{Size of functions per program for the training set (left) and the test set (right)}
    \label{fig:size_functions_per_program}
\end{figure}

Figs. \ref{fig:nb_functions_per_program}-\ref{fig:size_functions_per_program} provide a quantitative view of the resulting datasets. Fig. \ref{fig:nb_functions_per_program} shows the distribution of the number of functions per program.
In the training set, most programs contain between 10 and 20 functions, as explicitly required by the prompts. In the test set, generated by a different LLM, programs tend to be smaller, typically containing between 2 and 12 functions. This difference confirms that, despite identical prompt constraints, the two LLMs produce programs with systematically different functional-decomposition patterns, thereby supporting the presence of a distributional shift.

Fig. \ref{fig:size_functions} reports the distribution of individual function sizes (measured in characters). Training functions are significantly larger and more diverse, with a long-tail distribution where some functions reach several thousand characters. In contrast, test-set functions remain below roughly two thousand characters and are more tightly clustered around medium sizes. The broader and heavier-tailed distribution observed in the training set indicates greater intra-function complexity, whereas the tighter distribution in the test set reflects a different generation bias, further validating the assumed shift.

Fig. \ref{fig:size_functions_per_program} summarizes the total function size per program, showing that training programs span a broad range of overall complexity, often exceeding 10,000 characters, whereas test programs are shorter and more homogeneous. Taken together, these statistics confirm the intended distributional shift between the training and test sets induced by using two different LLMs, thereby providing a more challenging evaluation of our methodology.

As a result, the evaluation presented in the following sections measures not only memorization or interpolation within a fixed data distribution, but also the ability of the proposed pipeline to generalize across structurally different multi-function programs.

\subsection{Set-up}\label{set-up}
\begin{figure}[hbtp]
    \centering
    \includegraphics[width=0.38\textwidth]{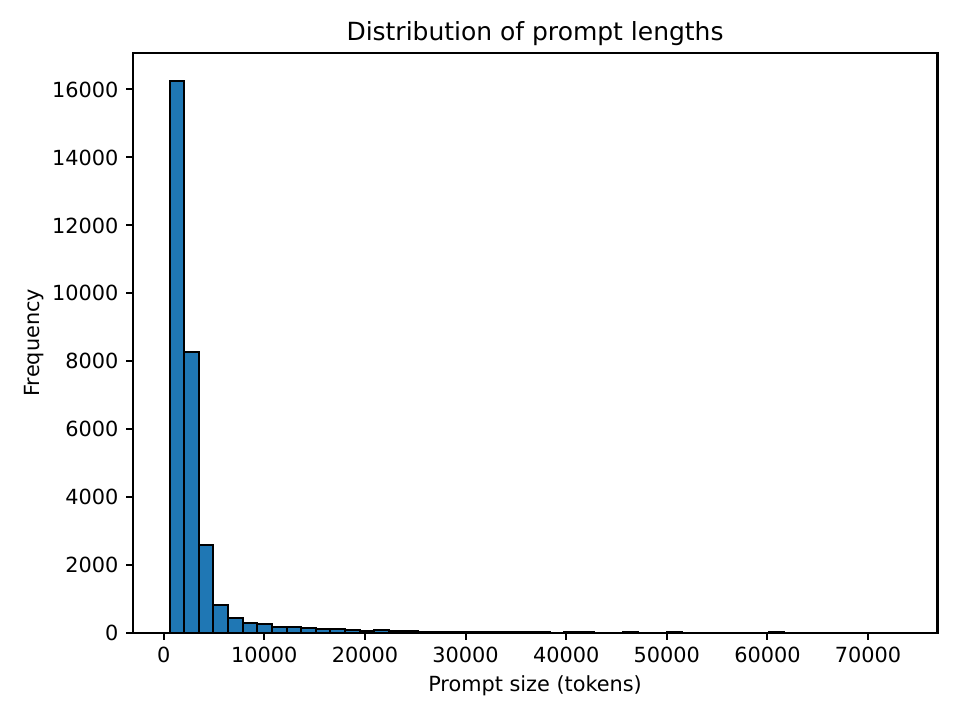}
    \caption{Training prompt lengths}
    \label{fig:training_prompt_length}
\end{figure}

To evaluate our approach under realistic resource constraints, we first fine-tuned the primary decompilation agent on a consumer-grade workstation. The hardware configuration was:
\begin{itemize}
    \item CPU: AMD Ryzen 9 5900HX
    \item RAM: 32 GB
    \item GPU: RTX 3080 (laptop, 16 GB VRAM)
\end{itemize}
Operating within this budget directly constrains sequence length, batch size, and memory footprint during training. In particular, the 16~GB of VRAM imposes a practical upper bound on the maximum input length that can be processed when using quantized adapters and memory-efficient attention mechanisms. To prevent out-of-memory errors while preserving most of the training data, we applied a length-based filter and discarded training prompts longer than 8,000 tokens. Fig.~\ref{fig:training_prompt_length} shows that assembly sequences exhibit a long-tailed length distribution; removing only the extreme tail preserved almost all examples while ensuring that each batch fit comfortably within our VRAM budget.

Training was performed as supervised fine-tuning in a chat-based format, where each data point corresponds to a system–user conversation derived from the prompts described in Fig. \ref{fig:ft_prompts}. For the primary agent, we adopted \texttt{Mistral-7B-Instruct-v0.3} as the base model and configured the training process to balance capacity with computational efficiency. Gradient accumulation was used to increase the effective batch size, operating with a micro-batch size of one and eight accumulation steps. To ensure that complete function bodies and their cross-function context were retained, input sequences were truncated to a maximum length of 8,192 tokens. In addition, mixed-precision training in \texttt{FP16} was enabled, and external logging was disabled in order to further reduce training overhead.

To make fine-tuning tractable on a single GPU, we relied on a combination of parameter-efficient adaptation, memory-efficient attention, and quantization.

\paragraph{PEFT/QLoRA} We adopted Parameter-Efficient Fine-Tuning (PEFT) \cite{peft} combined with Quantized Low-Rank Adaptation (QLoRA) \cite{qlora}. The base model is loaded in 4-bit NF4 precision using \texttt{BitsAndBytes}, while small, low-rank adapters are trained on top of it. Only these adapters ($\approx$0.29\% of total parameters) remain in higher precision, enabling substantial memory savings without degrading performance.
\paragraph{xFormers} We used xFormers \cite{xformers2022} attention kernels to reduce the memory and compute overhead of standard Transformer attention. xFormers can transparently replace default attention backends, providing faster training and allowing longer context lengths under the same hardware constraints.
\paragraph{Quantization} The 7B base model is loaded using 4-bit NF4 quantization with double quantization, following the QLoRA recipe. This reduces the model footprint to approximately 5–6 GB while keeping matrix multiplications in \texttt{FP16} for numerical stability.

Low-rank adapters are applied to the causal language-modeling head with rank $r=8$, scaling factor $\alpha=16$, and a dropout rate of $0.05$, following standard LoRA practice. We train for a single epoch over the filtered training set using a warmup--decay schedule; this epoch required roughly five days of fine-tuning on the laptop GPU.
During training, the token-level cross-entropy loss decreases from about \(1.2\) to values in the \(0.13\text{--}0.20\) range, and the gradient norm drops from roughly \(2.6\) to well below \(1.0\). This monotonic reduction in both loss and gradient norm indicates stable optimization dynamics, with no exploding gradients, despite the quantized, low-resource regime.

For the correction agent, we use a pre-quantized GGUF model (\texttt{Mistral-Small-3.2-24B-Instruct-2506-Q4\_K\_M}). This model is used only at inference time and loaded with a 4-bit K-means quantization scheme optimized for memory-constrained environments.

\subsection{LLM4Decompile adaptation}
We initially attempted to run the \texttt{LLM4Decompile-1.3B-v1.5} model locally on our consumer-grade workstation; however, runtime estimates exceeded 800~hours ($ \approx$ 33~days) for a single full pass on our dataset, rendering this configuration impractical. Consequently, we deployed the model on the \texttt{Alliance Canada} cluster, which provides a realistic execution environment for \texttt{LLM4Decompile} while allowing us to isolate the impact of our pipeline design rather than relying on raw hardware scaling.

As discussed in Section \ref{intro}, most existing LLM-based decompilation frameworks are designed for single-function programs. To provide a fair and representative comparison on multi-function binaries, we adapted \texttt{LLM4Decompile}—a widely used reference model family—to our setting. The original \texttt{LLM4Decompile} models were released in several sizes (1.3B, 6.7B, and 33B parameters) and assume that each input corresponds to a single function. In contrast, our dataset consists of multi-function C programs where functions share types, macros, and headers. Our objective was therefore twofold: (i) enable \texttt{LLM4Decompile} to operate on our dataset with minimal changes, and (ii) avoid any architectural or inference-level optimizations that might bias comparisons.
To address this, we introduced a unified header generation mechanism for each program. During preprocessing, a Python script analyzes all C source files and automatically produces a dedicated header that consolidates all preprocessor directives defined via \texttt{\#define}, all required system-level \texttt{\#include} statements (such as \texttt{<stdio.h>} and \texttt{<math.h>}), and the prototypes of all user-defined functions. This unified header is then included in each compilation unit, ensuring that every function can be compiled and processed independently while preserving cross-function dependencies. Importantly, this adaptation preserves the original inference structure of \texttt{LLM4Decompile}, which still receives a single assembly snippet per call and outputs a corresponding C function.

Running \texttt{LLM4Decompile} on our full test dataset required substantial compute resources. To remain faithful to the original implementation and avoid confounding factors, we did not apply additional acceleration or quantization beyond what is strictly necessary for deployment. All \texttt{LLM4Decompile} experiments were therefore conducted on the \texttt{Nibi} cluster of \texttt{Alliance Canada}, using nodes with:
\begin{itemize}
    \item CPU: Intel Xeon Platinum 8570 @ 2.10~GHz (300MB L3 cache)
    \item RAM: 16~GB
    \item GPU: NVIDIA H100 SXM (80~GB)
\end{itemize}

\subsection{Quantitative results}\label{sebsection:results}
We now present the experimental results for both our pipeline and the adapted \texttt{LLM4Decompile} baselines.

\paragraph{Metrics} We assess the quality of reconstructed programs using four complementary metrics. Structural fidelity is evaluated through the AST similarity metric defined in Algorithm \ref{alg:wl_ast_similarity}, which compares the abstract syntax trees of the original and reconstructed functions using Weisfeiler–Leman (WL) \cite{WeisfeilerLeman1968} subtree hashing. Each function is first parsed and represented as a multiset of WL labels, which encode increasingly context-sensitive subtree patterns over $t$ refinement iterations. Similarity between two functions is computed using the Jaccard similarity \cite{Jaccard1901} between the corresponding WL multisets, weighted by the combined subtree counts to emphasize structurally substantial matches. Finally, the global similarity score is normalized by the total structural size of both programs, yielding a bounded value in $[0,1]$.

\begin{equation}
\label{eq:levenshtein_cases}
d_{i,j} = \min\!
\begin{cases}
d_{i-1,j} + 1 \qquad \text{(deletion)}\\[2pt]
d_{i,j-1} + 1 \qquad \text{(insertion)}\\[2pt]
d_{i-1,j-1} + \mathbf{1}[s_i \ne t_j] \quad \text{(substitution)}
\end{cases}
\end{equation}

Textual faithfulness is captured by a syntax (lexical) similarity metric based on normalized Levenshtein edit distance \cite{levenshtein} between the original and generated source code (Equation \ref{eq:levenshtein_cases}). Syntactic and partial semantic correctness are further reflected in the compilation score, defined as the fraction of reconstructed programs that compile successfully without human intervention. Finally, behavioral correctness is measured through execution similarity, which runs LLM-generated test cases
on both the original and decompiled programs and compares their runtime outputs. Taken together, these metrics provide a holistic characterization of decompilation quality across structural, lexical, syntactic, and behavioral dimensions.

\begin{algorithm}[H]
\caption{Global AST Similarity via WL-Subtree Features}
\footnotesize
\label{alg:wl_ast_similarity}
\begin{algorithmic}[1]
\REQUIRE Original functions $O$ (indexed by name), candidate functions $C$ (indexed by name), WL iterations $t$

\STATE $\text{norm} \gets 0$, $\text{gain} \gets 0$
\STATE // Precompute features and total size for Original set
\FOR{each function $name, src$ in $O$}
    \STATE $\text{WL}(o), \text{size}(o) \gets \textsc{WLFeatures}(src, t)$
    \STATE $\text{norm} \gets \text{norm} + \text{size}(o)$
    \STATE Store features for $name$ in map $M_O$
\ENDFOR
\STATE // Process Candidate set and compute intersection gain
\FOR{each function $name, src$ in $C$}
    \STATE $\text{WL}(c), \text{size}(c) \gets \textsc{WLFeatures}(src, t)$
    \STATE $\text{norm} \gets \text{norm} + \text{size}(c)$
    
    \STATE Retrieve $\text{WL}(o), \text{size}(o)$ from $M_O[name]$
    \STATE $\text{sim} \gets \textsc{JaccardMultiset}(\text{WL}(o), \text{WL}(c))$
    \STATE $\text{gain} \gets \text{gain} + (\text{size}(o) + \text{size}(c)) \cdot \text{sim}$
\ENDFOR
\STATE \RETURN $\text{gain} / \text{norm}$
\end{algorithmic}
\end{algorithm}
Using these metrics, Table~\ref{tab:comparison_llm4decompile} reports the average scores of \texttt{LLM4Decompile} and our model on the test dataset. In terms of structural and textual fidelity, \texttt{LLM4Decompile-6.7B-v2} (Ref) achieves an AST similarity of $0.784$ and a lexical similarity of $0.780$, while our model attains the same AST similarity ($0.784$) and a slightly higher lexical similarity ($0.798$), effectively matching or marginally surpassing the strongest baseline on these dimensions. More importantly, our approach yields clear gains in end-to-end correctness: \texttt{LLM4Decompile-6.7B-v2} achieves a compilation score of $0.347$ and an execution similarity of $0.250$, whereas our pipeline improves these to $0.455$ and $0.319$, respectively. Thus, our approach produces code that is at least as close to the original in terms of structural and lexical similarity, while significantly improving compilability and behavioral correctness. These gains are particularly notable given that our fine-tuning is performed on a single laptop GPU, whereas \texttt{LLM4Decompile} was originally trained on multi-GPU A100 setups. Finally, we restrict our comparison to the 1.3B and 6.7B variants of \texttt{LLM4Decompile} because our own primary model is based on a 7B-class architecture; comparing to the 33B model would involve a substantially different hardware and deployment regime that is not representative of resource-constrained environments.

\begin{table}[h]
\centering
\footnotesize
\caption{Comparison of scores between \texttt{LLM4Decompile} models and the proposed two-stage decompilation pipeline.}
\label{tab:comparison_llm4decompile}
\resizebox{\textwidth}{!}{
\begin{tabular}{lcccc}
\toprule
\textbf{Model / Pipeline}                   & \textbf{AST similarity}   & \textbf{Lexical similarity}   & \textbf{Compilation rate} & \textbf{Execution similarity} \\
\midrule
LLM4Decompile-1.3B-v1.5                     & 0.101                     & 0.170                         & 0.005                     & 0.000                         \\
LLM4Decompile-6.7B-v1.5                     & 0.515                     & 0.509                         & 0.000                     & 0.000                         \\
LLM4Decompile-1.3B-v2                       & 0.743                     & 0.742                         & 0.261                     & 0.189                         \\
LLM4Decompile-6.7B-v2                       & 0.784                     & 0.780                         & 0.347                     & 0.250                         \\
\midrule
\textbf{Proposed two-stage decompilation}   & \textbf{0.784}            & \textbf{0.798}                & \textbf{0.455}            & \textbf{0.319}                \\
\bottomrule
\end{tabular}
}
\end{table}

\begin{figure}[hbtp]
    \centering
    \begin{minipage}[b]{0.48\textwidth}
        \centering
        \includegraphics[width=\linewidth]{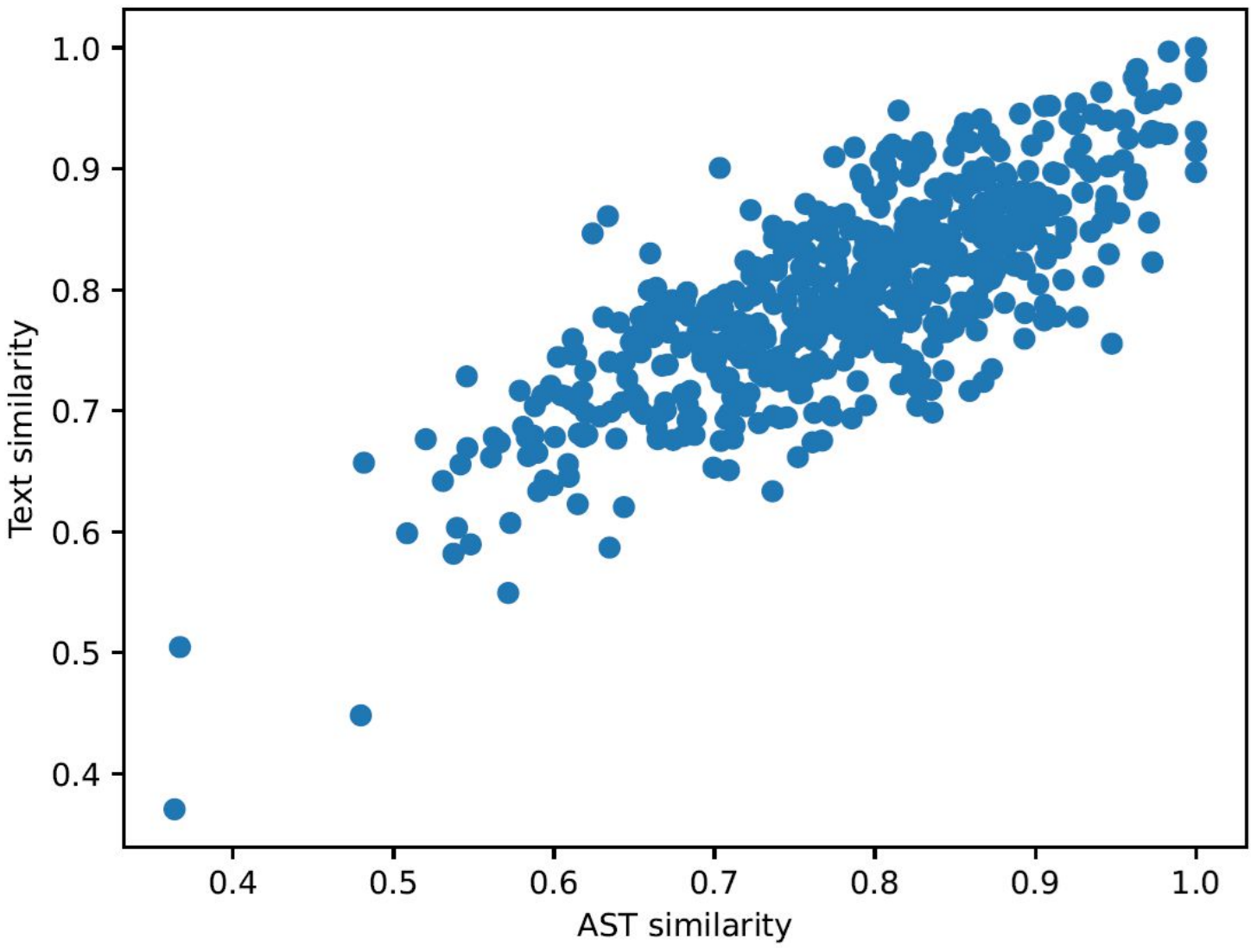}
        \caption{Relationship between AST-based and Text-based similarity scores}
        \label{fig:relation_ast_similarity}
    \end{minipage}
    \hfill 
    \begin{minipage}[b]{0.48\textwidth}
        \centering
        \includegraphics[width=\linewidth]{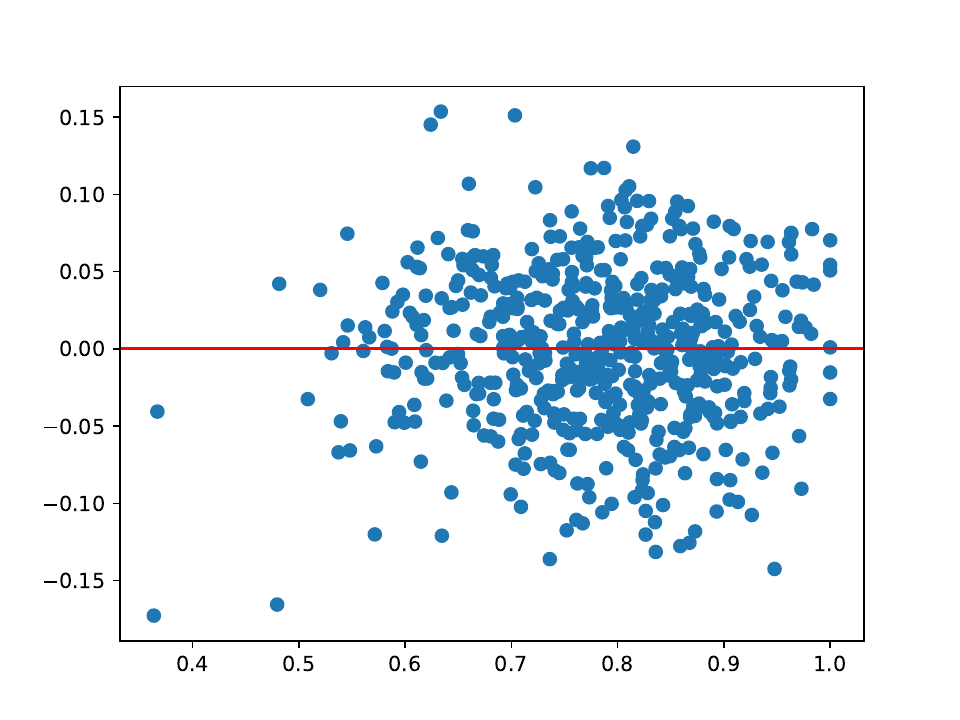}
        \caption{Residuals of the linear regression between AST-based and lexical similarity.}
        \label{fig:residuals_ast_similarity}
    \end{minipage}
\end{figure}

\paragraph{Correlation between AST and lexical similarity} To better understand the relationship between structural and lexical similarity, and consistent with the trend observed in Fig.~\ref{fig:relation_ast_similarity}, we analyze the association between AST similarity and normalized Levenshtein similarity using both rank-based and moment-based correlation measures. 

Textual similarity measured via Levenshtein distance captures surface-level lexical proximity, whereas the AST score based on Weisfeiler–Leman subtrees encodes deeper structural correspondence.
To quantify their relationship, we fit an ordinary least squares (OLS) linear regression~\cite{hastie_09_elements-of.statistical-learning} that models lexical similarity $y$ as a function of AST similarity $x$:

\begin{equation}
    \label{eq:ols_model}
    \hat{y} = \beta_0 + \beta_1 x + \varepsilon,
\end{equation}

where $\beta_0$ and $\beta_1$ denote the intercept and slope estimated by minimizing the residual sum of squares:

\begin{equation}
    \label{eq:ols_criterion}
    RSS = \min_{\beta_0, \beta_1} \sum_{i=1}^n (y_i - \beta_0 - \beta_1 x_i)^2.
\end{equation}

The fitted model yields $R^2 = 0.6106$, indicating that about 61\% of the variance in lexical similarity is explained by the AST-based measure.

Fig.~\ref{fig:residuals_ast_similarity} displays the residuals $\varepsilon_i = y_i - \hat{y}_i$. Their roughly homogeneous variance and dispersion around zero suggest no clear non-linearity or heteroscedasticity, supporting the linear model as a reasonable first-order approximation of the relationship. Nevertheless, the remaining unexplained variance confirms that AST-based and lexical similarity are not interchangeable, motivating the retention of both metrics in our evaluation. For instance, a model may successfully recover the exact logical structure and control flow of a program but use entirely different variable names (e.g., generic identifiers instead of meaningful domain-specific names). This scenario results in a low lexical similarity due to high character-level edit distance, yet maintains a high AST similarity because the structural hierarchy remains isomorphic. Conversely, a minor textual modification, such as displacing a single closing brace (\}), might keep the lexical similarity near-perfect while fundamentally breaking the nesting hierarchy of the Abstract Syntax Tree, causing the AST similarity to drop significantly.

\begin{figure}[hbtp]
    \centering
    \begin{minipage}[b]{0.48\textwidth}
        \centering
        \includegraphics[width=\linewidth]{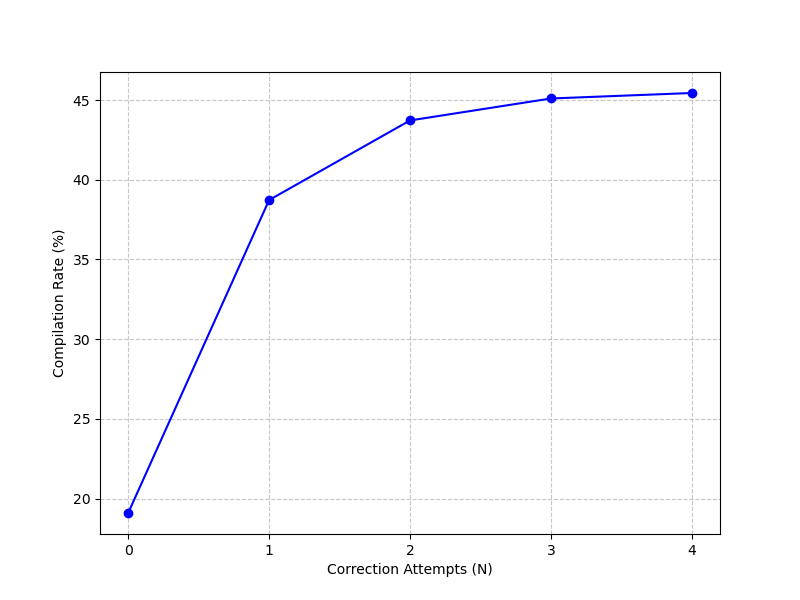}
        \caption{Compilation success rate on the test set depending on the correction attempt.}
        \label{fig:ablation}
    \end{minipage}
    \hfill 
    \begin{minipage}[b]{0.48\textwidth}
        \centering
        \includegraphics[width=\linewidth]{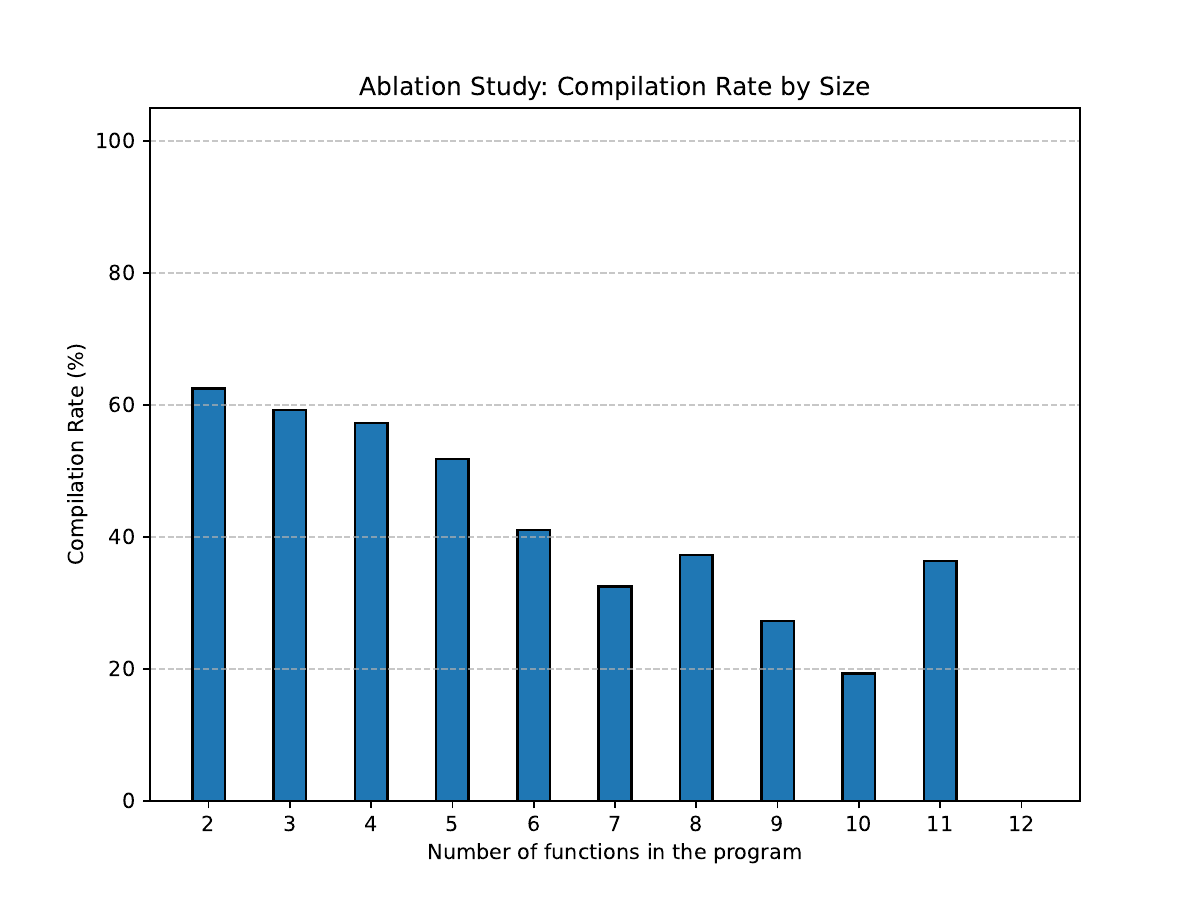}
        \caption{Compilation success rate on the test set depending on program complexity (number of functions).}
        \label{fig:ablation_size}
    \end{minipage}
\end{figure}

\paragraph{Ablation study on the test set} To better understand the factors contributing to our overall compilation rate of 45.5\% on the test set, we conducted an ablation study focusing on the error-correction loop and program complexity. We first evaluated the contribution of the secondary 24B-parameter correction agent as a function of the allowed number of correction attempts ($N$). As shown in Fig. \ref{fig:ablation}, relying solely on the primary decompilation agent ($N=0$) yields a baseline compilation rate of approximately 19\%. Introducing the correction loop significantly enhances performance, jumping to approximately 38.5\% after just one attempt. The performance continues to improve with subsequent iterations, but plateaus at our final reported rate of 45.5\% at $N=4$. This confirms that targeted, inference-only corrections based on compiler diagnostics successfully repair a large portion of syntax and cross-file dependency errors. We also analyzed the compilation success rate relative to the number of functions in the target program (Fig. \ref{fig:ablation_size}). The results demonstrate a clear inverse relationship: smaller programs achieve high compilation rates (up to 60\%), whereas more complex programs see their success rates degrade as cross-functional dependencies multiply. Notably, for a program containing 12 functions, the compilation success rate drops to 0. However, as previously illustrated in the test set distribution (Fig. \ref{fig:nb_functions_per_program}), programs of this size represent a marginal fraction of our dataset.

\paragraph{Resource utilization and energy consumption} Beyond structural and functional accuracy, the feasibility of deploying decompilation models on constrained devices depends heavily on resource (GPU and RAM) utilization and energy efficiency. We monitored energy consumption using CodeCarbon \cite{codeCarbon} on \texttt{Alliance Canada} cluster nodes. We compare our two-stage approach against three \texttt{LLM4Decompile} variants, selected because Section \ref{sebsection:results} shows that our approach achieves comparable or superior reconstruction quality, enabling a fair comparison between competitive systems.

\begin{table}[h]
\centering
\caption{Resource utilization and energy consumption comparison across models. "End" denotes end-to-end models, while "Ref" denotes refine-based approaches using Ghidra.}
\label{tab:energy_consumption}
\resizebox{\textwidth}{!}{
\begin{tabular}{lcccccc}
\toprule
\textbf{Model / Pipeline} & \textbf{Model Size (b)} & \textbf{Time (s)} & \textbf{Avg GPU Util (\%)} & \textbf{Avg VRAM (MB)} & \textbf{Max VRAM (MB)} & \textbf{Total Energy (kWh)} \\
\midrule
LLM4Decompile-6.7b-v1.5 (End) & 6.7 & 58,130 & 97.6 & 16,894 & 26,064 & 12.41 \\
LLM4Decompile-1.3b-v2 (Ref) & 1.3 & 203,238 & 10.7 & 4,667 & 4,904 & 13.65 \\
LLM4Decompile-6.7b-v2 (Ref) & 6.7 & 247,450 & 27.6 & 19,640 & 20,942 & 25.01 \\
\midrule
\textbf{Proposed two-stage (Total Pipeline)} & \textbf{-} & \textbf{39,087}  & \textbf{56.8} & \textbf{9,911} & \textbf{15,052} & \textbf{3.59} \\
\hspace{3mm}$\llcorner$ Stage 1 (Decompilation) & 7 & 29,863 & 48.8 & 8,325 & 8,516 & 2.19 \\
\hspace{3mm}$\llcorner$ Stage 2 (Correction) & 24 & 9,225 & 82.7 & 15,047 & 15,052 & 1.40 \\
\bottomrule
\end{tabular}
}
\end{table}

Table \ref{tab:energy_consumption} reports resource usage and total energy consumption for processing the full test dataset. Among the baselines, \texttt{LLM4Decompile-6.7B-v2} (Ref) consumed 25.01 kWh. This high consumption is primarily driven by the overhead of the classical analysis phase (Ghidra headless), which substantially increases end-to-end runtime ($\approx$ 247k seconds) and maintains significant GPU utilization.

In contrast, our proposed pipeline demonstrates a much lower energy footprint. Stage 1 (decompilation) consumed 2.19 kWh, and Stage 2 (selective correction) consumed 1.40 kWh, for a total of only 3.59 kWh. By eliminating reliance on heavy classical analysis tools and invoking the correction model only when compilation fails, our approach reduces energy consumption by approximately 85\% compared to \texttt{LLM4Decompile-6.7B-v2}, which achieves performance closest to ours. We also observe a 71-74\% reduction compared to \texttt{LLM4Decompile-1.3B-v2} and \texttt{LLM4Decompile-6.7B-v1.5}; these smaller margins are attributable to the former's smaller model size and the latter's exclusion of the Ghidra analysis process. These results demonstrate that our LLM-driven approach is not only competitive in code quality but also far more sustainable and suitable for resource-constrained environments where power budgets and runtime efficiency are critical.

Finally, the difference in average GPU utilization across baselines is explained by workload composition: the refine-based pipelines (\texttt{LLM4Decompile-1.3b-v2} (Ref) and \texttt{LLM4Decompile-6.7b-v2} (Ref) spend substantial time on CPU-bound decompiler analysis (Ghidra), whereas the end-to-end variant and our system spend most of their runtime in GPU-bound model inference. This results in higher average GPU utilization during end-to-end inference, even when overall energy consumption is not minimized. On the other hand, our model uses less VRAM than comparable \texttt{LLM4Decompile} baselines. As Table \ref{tab:energy_consumption} shows, we cannot run these versions on our consumer-grade workstation; indeed, both the average and maximum VRAM usage of the 6.7B versions exceed our GPU's capacity.

\section{Conclusion}\label{sec:conclusion}

This work demonstrates that effective LLM-based decompilation is achievable under stringent computational constraints. We introduced a pipeline that translates multi-function binaries into compilable, executable C code, using a single consumer-grade GPU for fine-tuning and a lightweight correction agent for post-processing. By constructing a large dataset of synthetically generated C programs and their assemblies—using two distinct LLMs to enforce a controlled distributional shift—we evaluated robustness and generalization in a realistic multi-function setting.

Our pipeline departs from existing approaches in several key aspects. First, unlike \texttt{LLM4Decompile}, which focuses on single-function programs and requires large-scale GPU clusters for training, we designed a methodology explicitly adapted to multi-function code and deployable on limited hardware. Our automatic unified-header generation preserves inter-function dependencies while remaining compatible with prior single-function inference frameworks. Second, our two-stage architecture restricts fine-tuning to a single agent while delegating compilation-error recovery to a non-fine-tuned, quantized model, thereby reducing training cost and overall computational footprint. Third, we introduced a comprehensive evaluation protocol combining structural, lexical, compilation, and behavioral metrics, enabling a nuanced assessment of decompilation quality.

Experimental results show that our approach not only matches but, in several cases, surpasses existing \texttt{LLM4Decompile} variants in both compilation and execution success, despite operating under a much smaller hardware budget. Furthermore, our energy analysis shows an approximately 85\% reduction in total energy consumption compared to refine-based baselines, supporting the practicality of resource-aware decompilation pipelines for embedded and constrained environments.

Future work includes incorporating richer program context (e.g., call graphs or inferred type constraints), exploring learning- or search-based refinement strategies, and extending the evaluation to real-world binaries rather than synthetic code generation.

\bibliographystyle{unsrt}  
\bibliography{references}  

@article{DecLLM,
author = {Wong, Wai Kin and Wu, Daoyuan and Wang, Huaijin and Li, Zongjie and Liu, Zhibo and Wang, Shuai and Tang, Qiyi and Nie, Sen and Wu, Shi},
title = {DecLLM: LLM-Augmented Recompilable Decompilation for Enabling Programmatic Use of Decompiled Code},
year = {2025},
issue_date = {July 2025},
publisher = {Association for Computing Machinery},
address = {New York, NY, USA},
volume = {2},
number = {ISSTA},
url = {https://doi.org/10.1145/3728958},
doi = {10.1145/3728958},
journal = {Proc. ACM Softw. Eng.},
month = jun,
articleno = {ISSTA081},
numpages = {24}
}

@article{DEGPT,
  title={DeGPT: Optimizing Decompiler Output with LLM},
  author={Peiwei Hu and Ruigang Liang and Kai Chen},
  journal={Proceedings 2024 Network and Distributed System Security Symposium},
  year={2024},
  url={https://api.semanticscholar.org/CorpusID:267622140}
}

@article{REFDecompile,
  title   = {Interactive End-to-End Decompilation via Large Language Models},
  author  = {Feng, Yunlong and Li, Bohan and Shi, Xiaoming and Zhu, Qingfu and Che, Wanxiang},
  journal = {Electronics},
  volume  = {14},
  number  = {22},
  pages   = {4442},
  year    = {2025},
  publisher = {MDPI},
  doi     = {10.3390/electronics14224442},
  note    = {Includes the ReF Decompile method (Relabeling and Function Call Enhanced Decompilation)}
}

@inproceedings{llm4decompile,
  title     = {LLM4Decompile: Decompiling Binary Code with Large Language Models},
  author    = {Tan, Hanzhuo and Luo, Qi and Li, Jing and Zhang, Yuqun},
  booktitle = {Proceedings of the 2024 Conference on Empirical Methods in Natural Language Processing},
  year      = {2024},
  publisher = {Association for Computational Linguistics},
  url       = {https://arxiv.org/abs/2403.05286}
}

@software{chatgpt2025,
  author  = {OpenAI},
  title   = {ChatGPT},
  version = {4o},
  note    = {Large Language Model},
  url     = {https://chat.openai.com/}
}

@software{gemini2025,
  author  = {Google},
  title   = {Gemini},
  version = {Gemini Pro 2.5},
  note    = {Large Language Model},
  url     = {https://gemini.google.com/}
}

@software{mongodb2025,
  author       = {{MongoDB Inc.}},
  title        = {MongoDB},
  note         = {Document-oriented database system},
  url          = {https://www.mongodb.com/}
}

@article{mistral,
  title        = {Mistral 7B},
  author       = {Jiang, Albert Q. and Sablayrolles, Alexandre and Roux, Antoine and others},
  journal      = {arXiv preprint arXiv:2310.06825},
  year         = {2023},
  url          = {https://arxiv.org/abs/2310.06825}
}

@Article{peft,
author={Ding, Ning
and Qin, Yujia
and Yang, Guang
and Wei, Fuchao
and Yang, Zonghan
and Su, Yusheng
and Hu, Shengding
and Chen, Yulin
and Chan, Chi-Min
and Chen, Weize
and Yi, Jing
and Zhao, Weilin
and Wang, Xiaozhi
and Liu, Zhiyuan
and Zheng, Hai-Tao
and Chen, Jianfei
and Liu, Yang
and Tang, Jie
and Li, Juanzi
and Sun, Maosong},
title={Parameter-efficient fine-tuning of large-scale pre-trained language models},
journal={Nature Machine Intelligence},
year={2023},
month={Mar},
day={01},
volume={5},
number={3},
pages={220-235},
issn={2522-5839},
doi={10.1038/s42256-023-00626-4},
url={https://doi.org/10.1038/s42256-023-00626-4}
}

@inproceedings{qlora,
author = {Dettmers, Tim and Pagnoni, Artidoro and Holtzman, Ari and Zettlemoyer, Luke},
title = {QLORA: efficient finetuning of quantized LLMs},
year = {2023},
publisher = {Curran Associates Inc.},
address = {Red Hook, NY, USA},
booktitle = {Proceedings of the 37th International Conference on Neural Information Processing Systems},
articleno = {441},
numpages = {28},
location = {New Orleans, LA, USA},
series = {NIPS '23}
}

@misc{xformers2022,
  title        = {xFormers: A modular and efficient library of Transformers components},
  author       = {Meta AI},
  howpublished = {\url{https://github.com/facebookresearch/xformers}},
}

@article{WeisfeilerLeman1968,
  author  = {B. Yu. Weisfeiler and A. A. Leman},
  title   = {The reduction of a graph to canonical form and the algebra which appears therein},
  journal = {Nauchno-Technicheskaya Informatsia, Ser. 2},
  number  = {9},
  pages   = {12--16},
  year    = {1968},
  note    = {Original in Russian; widely cited English translation available.}
}

@article{Jaccard1901,
  author  = {Paul Jaccard},
  title   = {\'Etude comparative de la distribution florale dans une portion des Alpes et du Jura},
  journal = {Bulletin de la Soci\'et\'e Vaudoise des Sciences Naturelles},
  volume  = {37},
  pages   = {547--579},
  year    = {1901}
}

@article{rice,
 ISSN = {00029947, 10886850},
 URL = {http://www.jstor.org/stable/1990888},
 author = {H. G. Rice},
 journal = {Transactions of the American Mathematical Society},
 number = {2},
 pages = {358--366},
 publisher = {American Mathematical Society},
 title = {Classes of Recursively Enumerable Sets and Their Decision Problems},
 urldate = {2025-11-14},
 volume = {74},
 year = {1954}
}

@book{hastie_09_elements-of.statistical-learning,
  author = {Hastie, Trevor and Tibshirani, Robert and Friedman, Jerome},
  edition = 2,
  publisher = {Springer},
  title = {The elements of statistical learning: data mining, inference and prediction},
  url = {http://www-stat.stanford.edu/~tibs/ElemStatLearn/},
  year = 2009
}

@article{survey_binary,
author = {Haq, Irfan Ul and Caballero, Juan},
title = {A Survey of Binary Code Similarity},
year = {2021},
issue_date = {April 2022},
publisher = {Association for Computing Machinery},
address = {New York, NY, USA},
volume = {54},
number = {3},
issn = {0360-0300},
url = {https://doi.org/10.1145/3446371},
doi = {10.1145/3446371},
journal = {ACM Comput. Surv.},
month = apr,
articleno = {51},
numpages = {38}
}

@inproceedings{Brumley2013NativeXD,
  title={Native x86 Decompilation Using Semantics-Preserving Structural Analysis and Iterative Control-Flow Structuring},
  author={David Brumley and Jonghyup Lee and Edward J. Schwartz and Maverick Woo},
  booktitle={USENIX Security Symposium},
  year={2013},
  url={https://api.semanticscholar.org/CorpusID:2385537}
}

@misc{ghidra2019,
  title={Ghidra Software Reverse Engineering Framework},
  author={{National Security Agency}},
howpublished = {\url{https://ghidra-sre.org}}
}

@inproceedings{schwartz2010using,
  title={Using Logic Programming to Recover C++ Classes from Executables},
  author={Schwartz, Edward J and Avgerinos, Thanassis and Brumley, David},
  booktitle={NDSS},
  year={2010}
}

@article{wang2020survey,
  title   = {A Survey of Machine Learning for Big Code and Naturalness},
  author  = {Allamanis, Miltiadis and Barr, Earl T. and Devanbu, Premkumar T. and Sutton, Charles},
  journal = {ACM Computing Surveys},
  volume  = {51},
  number  = {4},
  pages   = {81:1--81:37},
  year    = {2018},
  publisher = {ACM},
  doi     = {10.1145/3212695}
}

@InProceedings{cifuentes1994structuring,
author="Cifuentes, Cristina",
editor="Gyim{\'o}thy, Tibor",
title="Structuring decompiled graphs",
booktitle="Compiler Construction",
year="1996",
publisher="Springer Berlin Heidelberg",
address="Berlin, Heidelberg",
pages="91--105",
isbn="978-3-540-49939-8"
}

@inproceedings {sailr2023,
author = {Zion Leonahenahe Basque and Ati Priya Bajaj and Wil Gibbs and Jude O{\textquoteright}Kain and Derron Miao and Tiffany Bao and Adam Doup{\'e} and Yan Shoshitaishvili and Ruoyu Wang},
title = {Ahoy {SAILR}! There is No Need to {DREAM} of C: A {Compiler-Aware} Structuring Algorithm for Binary Decompilation},
booktitle = {33rd USENIX Security Symposium (USENIX Security 24)},
year = {2024},
isbn = {978-1-939133-44-1},
address = {Philadelphia, PA},
pages = {361--378},
url = {https://www.usenix.org/conference/usenixsecurity24/presentation/basque},
publisher = {USENIX Association},
month = aug
}

@inproceedings{
jiang2023nova,
title={Nova: Generative Language Models for Assembly Code with Hierarchical Attention and Contrastive Learning},
author={Nan Jiang and Chengxiao Wang and Kevin Liu and Xiangzhe Xu and Lin Tan and Xiangyu Zhang and Petr Babkin},
booktitle={The Thirteenth International Conference on Learning Representations},
year={2025},
url={https://openreview.net/forum?id=4ytRL3HJrq}
}

@inproceedings{slade2023,
  title     = {SLaDe: A Portable Small Language Model Decompiler for Optimized Assembly},
  author    = {Armengol-Estap{\'e}, Jordi and Woodruff, Jackson and Cummins, Chris and O'Boyle, Michael F. P.},
  booktitle = {Proceedings of the IEEE/ACM International Symposium on Code Generation and Optimization (CGO)},
  year      = {2024},
  url       = {https://arxiv.org/abs/2305.12520}
}

@inproceedings{tan2023btc,
  title     = {Beyond The C: Retargetable Decompilation using Neural Machine Translation},
  author    = {Hosseini, Iman and Dolan-Gavitt, Brendan},
  booktitle = {Proceedings of the Workshop on Binary Analysis Research (BAR)},
  year      = {2022},
  publisher = {Internet Society},
  doi       = {10.14722/bar.2022.23009},
  url       = {https://arxiv.org/abs/2212.08950}
}

@inproceedings{zhao2025sk2,
  title={SK²Decompile: From Skeleton to Semantics in LLM-Based Decompilation},
  author={Zhao, Ming and others},
  booktitle={USENIX Security},
  year={2025}
}

@article{agentsurvey,
author = {Wang, Luping and Chen, Sheng and Jiang, Linnan and Pan, Shu and Cai, Runze and Yang, Sen and Yang, Fei},
year = {2025},
month = {05},
pages = {},
title = {Parameter-efficient fine-tuning in large language models: a survey of methodologies},
volume = {58},
journal = {Artificial Intelligence Review},
doi = {10.1007/s10462-025-11236-4}
}

@misc{hexrays_ida,
  title        = {{IDA Pro} Disassembler},
  author       = {{Hex-Rays}},
  howpublished = {\url{https://hex-rays.com/products/ida/}},
}

@inproceedings{enders2023dewolf,
  author    = {Enders, Steffen and Behner, Eva-Maria C. and Bergmann, Niklas and Rybalka, Mariia and Padilla, Elmar and Xue, Er and Low, Henry and Sim, Nicholas},
  title     = {Dewolf: Improving Decompilation by leveraging User Surveys},
  booktitle = {Proceedings of the Workshop on Binary Analysis Research (BAR)},
  year      = {2023}
}

@inproceedings{tan2025decompilebench,
  title     = {Decompile-Bench: Million-Scale Binary-Source Function Pairs for Real-World Binary Decompilation},
  author    = {Tan, Hanzhuo and Tian, Xiaolong and Qi, Hanrui and Liu, Jiaming and Gao, Zuchen and Wang, Siyi and Luo, Qi and Li, Jing and Zhang, Yuqun},
  booktitle = {Proceedings of the 39th Conference on Neural Information Processing Systems (NeurIPS)},
  year      = {2025},
  note      = {To appear},
  url       = {https://arxiv.org/abs/2505.12668}
}

@misc{gcc,
  title        = {GCC: GNU Compiler Collection},
  author       = {{Free Software Foundation}},
  howpublished = {\url{https://gcc.gnu.org}},
}

@misc{radare2_tool,
  title        = {Radare2},
  author       = {Radare2 Team},
  howpublished = {\url{https://rada.re/n/}},
}

@article{survey_vulnerability_embedding,
author = {Qasem, Abdullah and Shirani, Paria and Debbabi, Mourad and Wang, Lingyu and Lebel, Bernard and Agba, Basile L.},
title = {Automatic Vulnerability Detection in Embedded Devices and Firmware: Survey and Layered Taxonomies},
year = {2021},
issue_date = {March 2022},
publisher = {Association for Computing Machinery},
address = {New York, NY, USA},
volume = {54},
number = {2},
issn = {0360-0300},
url = {https://doi.org/10.1145/3432893},
doi = {10.1145/3432893},
journal = {ACM Comput. Surv.},
month = mar,
articleno = {25},
numpages = {42}
}

@article{magnas,
author = {Odema, Mohanad and Bouzidi, Halima and Ouarnoughi, Hamza and Niar, Smail and Al Faruque, Mohammad Abdullah},
title = {MaGNAS: A Mapping-Aware Graph Neural Architecture Search Framework for Heterogeneous MPSoC Deployment},
year = {2023},
issue_date = {October 2023},
publisher = {Association for Computing Machinery},
address = {New York, NY, USA},
volume = {22},
number = {5s},
issn = {1539-9087},
url = {https://doi.org/10.1145/3609386},
doi = {10.1145/3609386},
journal = {ACM Trans. Embed. Comput. Syst.},
month = sep,
articleno = {108},
numpages = {26}
}

@misc{codeCarbon,
  author = {{The CodeCarbon Team}},
  title = {CodeCarbon},
  howpublished = {\url{https://codecarbon.io}},
  year = {2024}, 
  note = {Accessed: 2025-12-26}
}

@article{remend,
  title={REMEND: Neural Decompilation for Reverse Engineering Math Equations from Binary Executables},
    year={2025},
  author={Meet Udeshi and Prashanth Krishnamurthy and Ramesh Karri and Farshad Khorrami},
  journal={ACM Transactions on Intelligent Systems and Technology},
  url={https://api.semanticscholar.org/CorpusID:282394620}
}

@inproceedings{analysis_firmwares,
author = {Costin, Andrei and Zaddach, Jonas and Francillon, Aur\'{e}lien and Balzarotti, Davide},
title = {A large-scale analysis of the security of embedded firmwares},
year = {2014},
isbn = {9781931971157},
publisher = {USENIX Association},
address = {USA},
booktitle = {Proceedings of the 23rd USENIX Conference on Security Symposium},
pages = {95–110},
numpages = {16},
location = {San Diego, CA},
series = {SEC'14}
}

@inproceedings{exploring_embedded_debugging,
author = {Englhardt, Zachary and Li, Richard and Nissanka, Dilini and Zhang, Zhihan and Narayanswamy, Girish and Breda, Joseph and Liu, Xin and Patel, Shwetak and Iyer, Vikram},
title = {Exploring and Characterizing Large Language Models for Embedded System Development and Debugging},
year = {2024},
isbn = {9798400703317},
publisher = {Association for Computing Machinery},
address = {New York, NY, USA},
url = {https://doi.org/10.1145/3613905.3650764},
doi = {10.1145/3613905.3650764},
booktitle = {Extended Abstracts of the CHI Conference on Human Factors in Computing Systems},
articleno = {150},
numpages = {9},
location = {Honolulu, HI, USA},
series = {CHI EA '24}
}

@article{ravi_embedded,
author = {Ravi, Akshara and Chaturvedi, Vivek and Shafique, Muhammad},
title = {ViT4Mal: Lightweight Vision Transformer for Malware Detection on Edge Devices},
year = {2023},
issue_date = {October 2023},
publisher = {Association for Computing Machinery},
address = {New York, NY, USA},
volume = {22},
number = {5s},
issn = {1539-9087},
url = {https://doi.org/10.1145/3609112},
doi = {10.1145/3609112},
journal = {ACM Trans. Embed. Comput. Syst.},
month = sep,
articleno = {117},
numpages = {26}
}

@article{fuzzing_embedded,
author = {Yun, Joobeom and Rustamov, Fayozbek and Kim, Juhwan and Shin, Youngjoo},
title = {Fuzzing of Embedded Systems: A Survey},
year = {2022},
issue_date = {July 2023},
publisher = {Association for Computing Machinery},
address = {New York, NY, USA},
volume = {55},
number = {7},
issn = {0360-0300},
url = {https://doi.org/10.1145/3538644},
doi = {10.1145/3538644},
journal = {ACM Comput. Surv.},
month = dec,
articleno = {137},
numpages = {33}
}

@article{fuss,
author = {Jayasena, Aruna and Nallapaneni, Sai Suprabhanu and Mishra, Prabhat},
title = {FuSS: Coverage-Directed Hardware Fuzzing with Selective Symbolic Execution},
year = {2025},
issue_date = {September 2025},
publisher = {Association for Computing Machinery},
address = {New York, NY, USA},
volume = {24},
number = {5s},
issn = {1539-9087},
url = {https://doi.org/10.1145/3760529},
doi = {10.1145/3760529},
journal = {ACM Trans. Embed. Comput. Syst.},
month = sep,
articleno = {93},
numpages = {24}
}

@inproceedings{memory_mapping,
author = {Won, Jun Yeon and Wen, Haohuang and Lin, Zhiqiang},
title = {What You See is Not What You Get: Revealing Hidden Memory Mapping for Peripheral Modeling},
year = {2022},
isbn = {9781450397049},
publisher = {Association for Computing Machinery},
address = {New York, NY, USA},
url = {https://doi.org/10.1145/3545948.3545957},
doi = {10.1145/3545948.3545957},
booktitle = {Proceedings of the 25th International Symposium on Research in Attacks, Intrusions and Defenses},
pages = {200–213},
numpages = {14},
location = {Limassol, Cyprus},
series = {RAID '22}
}

@article{slim,
author = {Xu, Weihong and Choi, Haein and Hsu, Po-Kai and Yu, Shimeng and Simunic, Tajana},
title = {SLIM: A Heterogeneous Accelerator for Edge Inference of Sparse Large Language Model via Adaptive Thresholding},
year = {2025},
publisher = {Association for Computing Machinery},
address = {New York, NY, USA},
issn = {1539-9087},
url = {https://doi.org/10.1145/3750727},
doi = {10.1145/3750727},
note = {Just Accepted},
journal = {ACM Trans. Embed. Comput. Syst.},
month = jul
}

@article{tinybox,
author = {Pavan, Massimo and Ostrovan, Eugeniu and Caltabiano, Armando and Roveri, Manuel},
title = {TyBox: An Automatic Design and Code Generation Toolbox for TinyML Incremental On-Device Learning},
year = {2024},
issue_date = {May 2024},
publisher = {Association for Computing Machinery},
address = {New York, NY, USA},
volume = {23},
number = {3},
issn = {1539-9087},
url = {https://doi.org/10.1145/3604566},
doi = {10.1145/3604566},
journal = {ACM Trans. Embed. Comput. Syst.},
month = may,
articleno = {42},
numpages = {27}
}

@article{polar,
author = {Luo, Zhengxiong and Zuo, Feilong and Jiang, Yu and Gao, Jian and Jiao, Xun and Sun, Jiaguang},
title = {Polar: Function Code Aware Fuzz Testing of ICS Protocol},
year = {2019},
issue_date = {October 2019},
publisher = {Association for Computing Machinery},
address = {New York, NY, USA},
volume = {18},
number = {5s},
issn = {1539-9087},
url = {https://doi.org/10.1145/3358227},
doi = {10.1145/3358227},
journal = {ACM Trans. Embed. Comput. Syst.},
month = oct,
articleno = {93},
numpages = {22}
}

@misc{mistraltriangle,
  title        = {Mistral-Small-3.2-24B-Instruct-2506-Q4\_K\_M},
  author       = {{Triangle104}},
  year         = {2025},
  howpublished = {\url{https://huggingface.co/Triangle104/Mistral-Small-3.2-24B-Instruct-2506-Q4_K_M-GGUF}},
  note         = {Quantized GGUF model on Hugging Face; based on Mistral-Small-3.2-24B-Instruct-2506}
}

@inproceedings{ExeBench,
author = {Armengol-Estap\'{e}, Jordi and Woodruff, Jackson and Brauckmann, Alexander and Magalh\~{a}es, Jos\'{e} Wesley de Souza and O'Boyle, Michael F. P.},
title = {ExeBench: an ML-scale dataset of executable C functions},
year = {2022},
isbn = {9781450392730},
publisher = {Association for Computing Machinery},
address = {New York, NY, USA},
url = {https://doi.org/10.1145/3520312.3534867},
doi = {10.1145/3520312.3534867},
booktitle = {Proceedings of the 6th ACM SIGPLAN International Symposium on Machine Programming},
pages = {50–59},
numpages = {10},
location = {San Diego, CA, USA},
series = {MAPS 2022}
}

@book{levenshtein,
author = {Miller, Frederic P. and Vandome, Agnes F. and McBrewster, John},
title = {Levenshtein Distance: Information theory, Computer science, String (computer science), String metric, Damerau?Levenshtein distance, Spell checker, Hamming distance},
year = {2009},
isbn = {6130216904},
publisher = {Alpha Press}
}

\end{document}